%% file: apssamp.tex
\documentclass[aps,prl,twocolumn,reprint,amsmath,amssymb]{revtex4-2}

\usepackage{graphicx}
\usepackage{dcolumn}
\usepackage{bm}
\usepackage{dsfont}

\begin{document}

\title{Screening mass of the critical $3d$ Ising model from thermal bootstrap}%

\author{Julien Barrat}
\affiliation{Department of Physics, Princeton University, Princeton, NJ 08544, USA}%

\date{\today}

\begin{abstract}
At finite temperature, spin correlations in the critical $3d$ Ising model are screened: they decay at long distances with the thermal mass, while their short-distance behavior is fixed by the thermal OPE.
We connect the two regimes with a positive spectral representation, sum rules for its moments, and a model of the continuum near threshold supported by lattice data.
With the one-point functions of the two available bootstrap determinations, we estimate $m_\text{th} \beta = 0.82(4)$ and $0.79(8)$, in agreement with our Monte Carlo value $0.834(9)$ and with recent Monte Carlo determinations.
\end{abstract}

\maketitle

\section{Introduction}
\label{sec:Introduction}

Finite-temperature physics shows universal behavior near a quantum critical point~\cite{Sachdev:2011fcc}.
In the two-dimensional transverse-field Ising model, whose critical point is described by the $3d$ Ising conformal field theory (CFT), imaginary time turns into a circle of length $\beta = \hbar/k_\text{B} T$, and equal-time spin correlations decay with correlation length $\xi = \hbar v/(k_\text{B} T\, m_\text{th} \beta)$.
Here, $v$ is the velocity of excitations, while $m_\text{th} \beta$ is a universal number known as the thermal (or screening) mass of the spin field.
It can be measured in quantum magnets or from site-resolved snapshots in Rydberg-atom arrays~\cite{Scholl:2020hzx,Ebadi:2020ldi}.

\begin{figure}[t]
    \includegraphics[width=\columnwidth]{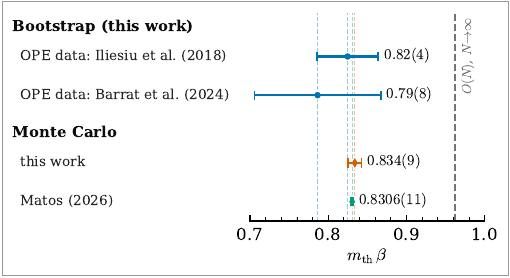}
    \caption{Summary of the results of this paper, compared to Monte Carlo estimates of the thermal mass.
    In the top panel, we show the bootstrap estimates of this work, using the thermal OPE data sets of, respectively, Refs.~\cite{Iliesiu:2018zlz} and \cite{Barrat:2025wbi}.
    In the bottom panel, we provide the lattice value obtained in this paper, as well as the screening mass of Ref.~\cite{Matos:inprep}.
    We also show the large-$N$ value of the $\mathrm{O}(N)$ model for reference~\cite{Sachdev:1993pr}.}
    \label{fig:results}
\end{figure}

Determining $m_\text{th} \beta$ from first principles is hard, because it governs correlations at distances $x \gg \beta$, where no small parameter is available and the $\varepsilon$ expansion is not systematic~\cite{Sachdev:1996ed}.
It is known at large $N$ for the $\mathrm{O}(N)$ model~\cite{Chubukov:1993aau,Sachdev:1993pr}, while for the $3d$ Ising model it was recently determined from Monte Carlo simulations~\cite{Matos:inprep} (see also Refs.~\cite{Matos:2026kgi,Wei:inprep}).
The thermal bootstrap~\cite{El-Showk:2011yvt,Iliesiu:2018fao,Gobeil:2018fzy,Petkou:2018ynm,Iliesiu:2018zlz,Manenti:2019wxs,Marchetto:2023fcw,Marchetto:2023xap,Buric:2024kxo,Barrat:2025wbi,Barrat:2025nvu,Buric:2025fye,Niarchos:2025cdg,Barrat:2025twb,Barrat:2026jfg,Guo:2026xyl} determines instead the thermal one-point functions of low-lying operators, which control the behavior of correlators at distances shorter than $\beta$ through the operator product expansion (OPE).
These one-point functions have also been related to fuzzy-sphere CFT data through the eigenstate thermalization hypothesis and Boltzmann sums~\cite{Fardelli:2026zas,Fitzpatrick:2026ldc}.
In this work, we connect the two regimes and match quantitatively a spectral representation to the thermal OPE.
Combining the OPE data with positivity, spectral sum rules and an appropriate model of the continuum, we obtain the first bootstrap estimate of $m_\text{th} \beta$ for the critical $3d$ Ising model, in agreement with recent Monte Carlo determinations (see Fig.~\ref{fig:results}).

\section{The critical $3d$ Ising model at finite temperature}
\label{sec:TheCritical3dIsingModelAtFiniteTemperature}

The lowest non-trivial operator of the $3d$ Ising CFT is the spin field $\sigma$, of scaling dimension $\Delta_\sigma = 0.5181489(10)$~\cite{Kos:2016ysd}.
At temperature $T = 1/\beta$, the theory lives on $S_\beta^1 \times \mathbb{R}^2$, and our main object of interest is the two-point function
\begin{equation}
    g(\tau, x)
    =
    \langle
    \sigma (\tau, \vec{x}) \sigma (0,\vec{0})
    \rangle_\beta\,,
    \qquad 
    x = |\vec{x}|\,,
    \label{eq:g}
\end{equation}
normalized such that $g(\tau,x) \sim (\tau^2 + x^2)^{-\Delta_\sigma}$ at short distances.
The function $g(\tau,x)$ is periodic in $\tau$ (the KMS condition)~\cite{Kubo:1957mj,Martin:1959jp} and, by reflection symmetry, invariant under $\tau \to \beta - \tau$.
We define its average over the circle (the thermal zero mode) via
\begin{equation}
    G(x)
    =
    \int_0^\beta \mathrm{d}\tau\, g(\tau,x)\,.
    \label{eq:G}
\end{equation}
The theory is effectively two-dimensional and massive at $x \gg \beta$, and $G(x) \sim e^{- m_\text{th} x}$ defines the thermal mass, that of the lightest $\mathbb{Z}_2$-odd excitation.
In the $\mathrm{O}(N \to \infty)$ model, $m_\text{th} \beta = 2 \log \left( \frac{1 + \sqrt{5}}{2} \right) \sim 0.962$~\cite{Sachdev:1993pr}.

\paragraph*{Thermal OPE.}
At finite temperature, the OPE is convergent for $r = \sqrt{\tau^2 + x^2} < \beta$~\cite{Iliesiu:2018fao} and reads
\begin{equation}
    g(\tau,x)
    =
    \sum_{\mathcal{O}}
    \frac{a_{\mathcal{O}}}{\beta^{\Delta_{\mathcal{O}}}}
    r^{\Delta_\mathcal{O} - 2 \Delta_\sigma}
    P_J \left( \frac{\tau}{r} \right)\,,
    \label{eq:ope}
\end{equation}
with $P_J$ the Legendre polynomials.
The sum runs over $\mathbb{Z}_2$-even operators $\mathcal{O}$ of dimension $\Delta_{\mathcal{O}}$ and even spin $J$, with $a_{\mathds{1}} = 1$.
The lowest operators are $\epsilon$, the stress tensor $T$ and $\epsilon'$, whose thermal coefficients were estimated in two bootstrap analyses based on the Lorentzian inversion formula~\cite{Caron-Huot:2017vep,Iliesiu:2018zlz} and KMS sum rules~\cite{Barrat:2025wbi}.
We use both data sets, which are gathered in Table~\ref{tab:data}.
For the next operators, $C$ and $T'$, we use the values of Ref.~\cite{Iliesiu:2018zlz} for both data sets, since Ref.~\cite{Barrat:2025wbi} did not estimate their contribution.

\begin{table}[t]
    \caption{Low-lying operators in $\sigma\times\sigma$: dimension, spin and thermal coefficient in the normalization of Eq.~\eqref{eq:ope}, from Refs.~\cite{Iliesiu:2018zlz} (IKS) and \cite{Barrat:2025wbi} (BMMP).
    The numbers marked with $^*$ are extracted from figures of Ref.~\cite{Iliesiu:2018zlz}.}
    \label{tab:data}
    \begin{ruledtabular}
        \begin{tabular}{lcccc}
            $\mathcal{O}$ & $\Delta_{\mathcal{O}}$ & $J$ & $a_{\mathcal{O}}$ (IKS) & $a_{\mathcal{O}}$ (BMMP)\\ \hline
            $\epsilon$ & 1.412625(10)~\cite{Kos:2016ysd} & 0 & 0.672(74) & 0.75(15)\\
            $T$ & 3 & 2 & 1.96(2) & 1.97(7)\\
            $\epsilon'$ & 3.8295(6)~\cite{Reehorst:2021hmp} & 0 & 0.17(2) & 0.19(6)\\
            $C$ & 5.02267(3)~\cite{Simmons-Duffin:2016wlq} & 4 & 1.99$^*$ & \\
            $T'$ & 5.5092(4)~\cite{Simmons-Duffin:2016wlq} & 2 & 0.19$^*$ &
        \end{tabular}
    \end{ruledtabular}
\end{table}

\section{IR: Spectral representation}
\label{sec:IRSpectralRepresentation}

We quantize the theory by choosing the direction $x_1$ as the time direction, i.e., on the slice $S_\beta^1 \times \mathbb{R}$, where the thermal state becomes the vacuum $|\Omega\rangle$~\cite{Iliesiu:2018fao}.
States carry momentum $2\pi n/\beta$ along the circle and, since rotations of the $(x_1, x_2)$ plane are Lorentz transformations, a mass $M$.
Inserting a complete basis of states into Eq.~\eqref{eq:g}, integrating over the momentum along $x_2$ and averaging over $\tau$, which keeps only $n=0$, gives the K\"all\'en--Lehmann representation~\cite{Kallen:1952zz,Lehmann:1954xi},
\begin{equation}
    G(x)
    =
    \int_0^\infty \mathrm{d}M^2\, \rho(M^2)\, K_0 (M x)\,,
    \label{eq:specG}
\end{equation}
with $\rho(M^2) = \frac{1}{2\pi} \sum_\alpha \delta(M^2 - M_\alpha^2) |\langle \alpha | \sigma(0) | \Omega \rangle|^2$ the spectral density of $\sigma$, where the sum runs over states at rest with $n=0$.
In particular, $\rho(M^2) \geq 0$.

We now assume that the effective two-dimensional theory is gapped with unbroken $\mathbb{Z}_2$, which need not hold in general CFTs~\cite{Chai:2020zgq,Komargodski:2024zmt}, and that the lightest odd state is an isolated particle of mass $m_\text{th}$, contributing $\frac{Z}{2\pi} \delta (M^2 - m_\text{th}^2)$ to $\rho$.
Since two-particle states are $\mathbb{Z}_2$-even, the continuum $\rho_c \geq 0$ then starts at $3 m_\text{th}$, which results in
\begin{equation}
    G(x)
    =
    \frac{Z}{2\pi} K_0 (m_\text{th} x)
    +
    \int_{9 m_\text{th}^2}^\infty \mathrm{d}M^2\,
    \rho_c (M^2)\, K_0 (M x)\,.
    \label{eq:Gsplit}
\end{equation}
This form is an assumption: it requires that there are no other light $\mathbb{Z}_2$-odd particles, and no $\mathbb{Z}_2$-even bound states below $2m_\text{th}$, which would open an odd continuum below $3m_\text{th}$.
It is consistent with the lattice wall correlator, discussed in the comparison to Monte Carlo below, which shows no sign of additional odd states below the continuum and disfavors extra weight near $3 m_\text{th}$~\cite{SM}.
The unknowns in Eq.~\eqref{eq:Gsplit} are $m_\text{th}$, $Z$ and $\rho_c$.

\section{UV: OPE with GFF towers}
\label{sec:UVOPEWithGFFTowers}

We now treat the OPE side.
The terms in Eq.~\eqref{eq:ope} are not periodic as such, in particular if the OPE is truncated to include only a few light operators.
KMS is restored only by adding an infinite number of ``heavy'' operators, such as the double twists $[\sigma \sigma]_{n,J}$, which have dimensions asymptotically approaching $2\Delta_\sigma + 2n + J$.
We fold the integral using the symmetry $\tau \to \beta - \tau$,
\begin{equation}
    G(x)
    =
    2 \int_0^{\beta/2} \mathrm{d}\tau\, g(\tau, x)\,,
    \label{eq:kms}
\end{equation}
such that the whole integration range lies at $r < \beta$ and the OPE converges for all $x < \sqrt{3} \beta/2 \sim 0.87 \beta$.

\paragraph*{Resummation.}
We make the standard assumption that the double-twist operators dominate and approximate them as those of a generalized free field (GFF) of dimension $\Delta_\sigma$~\cite{Iliesiu:2018fao,Marchetto:2023xap,Barrat:2025nvu}.
After summing and integrating, we obtain
\begin{equation}
    G_\text{GFF}(x)
    =
    B \left( \frac{1}{2}, \Delta_\sigma - \frac{1}{2} \right) x^{1 - 2 \Delta_\sigma}\,.
    \label{eq:gff}
\end{equation}
We correct this equation for the low-lying spectrum by adding $\epsilon$ and $\epsilon'$, replacing the double-twist operators $(n,J) = \lbrace (0,2), (0,4), (1,2) \rbrace$ by, respectively, $T$, $C$ and $T'$, and subtracting the whole family of scalar double twists $[\sigma \sigma]_{n,0}$, since they have no Ising counterpart.
Setting $\beta=1$ without loss of generality, this gives
\begin{align}
    G_\text{OPE}(x)={}&G_\text{GFF}(x)-2\!\int_0^{1/2}\!\!\mathrm{d}\tau\,S(r)\nonumber\\
    &+\!\!\sum_{\mathcal{O}=\epsilon,T,\epsilon',C,T'}\!\!a_{\mathcal{O}}I_{\mathcal{O}}(x)-\!\!\sum_{(n,J)}a^\text{GFF}_{n,J}I_{n,J}(x)\,,
    \label{eq:Gope}
\end{align}
with $I_{\mathcal{O}}(x) = 2\int_0^{1/2} \mathrm{d}\tau\, r^{-2s_{\mathcal{O}}}P_J(\tau/r)$, $s_{\mathcal{O}} = \Delta_\sigma - \Delta_{\mathcal{O}}/2$, $I_{n,J}$ the same at $\Delta_{\mathcal{O}} = 2\Delta_\sigma + 2n + J$ for the three replaced double twists, $S(r)$ the sum of the scalar double twists, and $a^\text{GFF}_{n,J}$ the GFF coefficients~\cite{SM}.
We observe that correcting the other double twists for their anomalous dimensions and coefficients, and adding the family $[\epsilon\epsilon]_0$, changes $m_\text{th} \beta$ by only $4 \times 10^{-4}$~\cite{SM}.
The next operators, $\epsilon''$, $T''$ and $\epsilon'''$, have unknown thermal coefficients; for $|a_{\mathcal{O}}| \leq 0.2$, they appear to change the final estimate by at most $3 \times 10^{-3}$~\cite{SM}.
We thus consider Eq.~\eqref{eq:Gope} in the following as accurate enough for the purposes of this paper.

\paragraph*{Short-distance structure.}
At small $x$, each term in Eq.~\eqref{eq:Gope} consists of a Taylor series in $x^2$ plus one non-analytic power, which comes from $\tau \sim x$,
\begin{equation}
    I_{\mathcal{O}}(x)\supset x^{1-2s_{\mathcal{O}}}\!\int_{-\infty}^{\infty}\!\mathrm{d}t\,\frac{P_J\big(t/\sqrt{t^2+1}\big)}{(t^2+1)^{s_{\mathcal{O}}}}\,,
    \label{eq:nonan}
\end{equation}
where the integral is defined by analytic continuation in $s_{\mathcal{O}}$.
The GFF term in Eq.~\eqref{eq:gff} is itself of this form, while the GFF double twists contribute only to the Taylor series.

\section{Matching UV and IR}
\label{sec:MatchingUVAndIR}

We now determine the unknowns of Eq.~\eqref{eq:Gsplit} by equating it with Eq.~\eqref{eq:Gope}, valid for $x < 0.87 \beta$.
Our strategy is to write an Ansatz for the spectral density and to fix each of its ingredients with one property of the OPE.

\paragraph*{Ansatz.}
We take
\begin{equation}
    \rho(M^2)
    =
    \frac{Z}{2\pi}\, \delta(M^2 - m_\text{th}^2)
    +
    \rho_c(M^2)
    +
    w\, \delta(M^2 - M_w^2)\,,
    \label{eq:ansatz}
\end{equation}
where the continuum $\rho_c$ starts at $3m_\text{th}$ and the role of the weight $w$ at $M_w$ is explained in step 3.

\paragraph*{Step 1: continuum from non-analytic powers.}
A scale-free power tail of $\rho$ produces a pure power of $x$,
\begin{equation}
    \int_0^\infty \mathrm{d} M^2\,
    (M^2)^{s-\frac{3}{2}} K_0 ( M x ) = 4^{s-1}\,
    \Gamma \big( s - \frac{1}{2} \big)^2\,
    x^{1-2s}\,,
    \label{eq:mellin}
\end{equation}
while a finite range of masses only produces a Taylor series in $x^2$ and terms $x^{2n}\log(x)$.
Comparing with Eq.~\eqref{eq:nonan}, each operator therefore fixes one tail of the density,
\begin{equation}
    \rho(M^2)
    \sim
    \sum_{\mathcal{O}} c_{\mathcal{O}}\,
    (M^2)^{s_{\mathcal{O}}-3/2}
    \qquad
    (M\to\infty),
    \label{eq:tails}
\end{equation}
where $c_{\mathcal{O}}$ is the integral in Eq.~\eqref{eq:nonan} times $a_{\mathcal{O}}/[4^{s_{\mathcal{O}} - 1} \Gamma(s_{\mathcal{O}}-\frac{1}{2})^2]$.
This assumes that $\rho$ admits an asymptotic power expansion, of which the OPE fixes only the power-law part.\footnote{See Refs.~\cite{Caron-Huot:2009ypo,Jia:2026ryl,Grassi:2026ekz} for further discussion on the OPE in momentum space and how it relates to oscillating or exponentially small pieces, and Ref.~\cite{Afkhami-Jeddi:2025wra} for their relation to the black-hole singularity in holography.}
The identity gives the $T=0$ density $\rho_0 = c_\text{UV} (M^2)^{\Delta_\sigma - 3/2}$, with $c_\text{UV} = 0.0370$, and the other tails decay faster.

\begin{figure}[t]
    \includegraphics[width=\columnwidth]{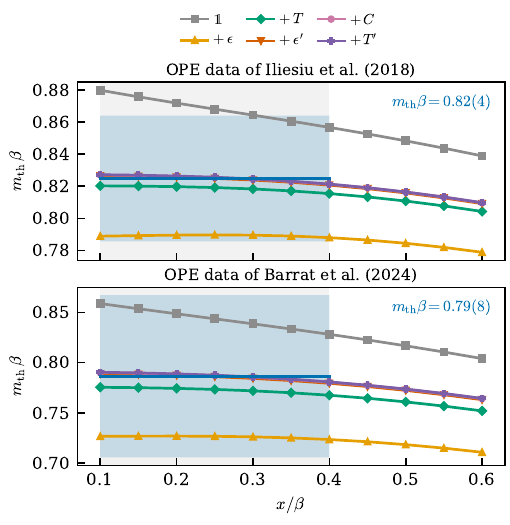}
    \caption{Thermal mass from matching at a single point $x$, for the OPE data of Refs.~\cite{Iliesiu:2018zlz} (top) and \cite{Barrat:2025wbi} (bottom), adding the spectral tails one by one starting from the identity alone (mean over $M_L\beta=4$, $2\pi$).
    The slow decrease with $x$ reflects the omitted operators, whose contribution grows towards $x=0.87\,\beta$, and the spectral model.
    Blue line and band: final estimate and uncertainty, over the window $0.1\le x/\beta\le 0.4$.}
    \label{fig:matching}
\end{figure}

This asymptotic expansion is reliable only at large $M$: at $M=10/\beta$, all operators beyond $T$ and up to $\Delta \sim 11.5$ contribute below $1\%$ of $\rho_0$, while at $M=4/\beta$ those of $C$ and $T'$ already reach $-0.2\,\rho_0$~\cite{SM}.
Keeping only the terms that can be trusted, we take, for $M \ge 3m_\text{th}$,
\begin{equation}
    \rho_c(M^2)
    =
    \rho_0(M^2)
    +
    \sum_{\mathcal{O}} \Theta(M-M_{\mathcal{O}})\, c_{\mathcal{O}}\, (M^2)^{s_{\mathcal{O}}-\frac{3}{2}}\,,
    \label{eq:rhoc}
\end{equation}
with $M_{\mathcal{O}} = M_L$ for $\epsilon$, $T$, $\epsilon'$ and $M_{\mathcal{O}} = M_\text{UV}$ for $C$, $T'$, where $M_L\beta = 4$ or $2\pi$ and $M_\text{UV}\beta = 10$.
Setting $\rho_c = \rho_0$ near threshold is the main assumption of the model.

\paragraph*{Step 2: residue from the absence of $\log(x)$.}
A term $\log (x)$ in the OPE requires an operator with $\Delta_{\mathcal{O}} = 2\Delta_\sigma - 1 \sim 0.04$, which is forbidden by unitarity.
Since $K_0 (Mx) \sim - \log (Mx)$ at small $x$, the spectral density must satisfy\footnote{This is closely related to the sum rules discussed in~\cite{Arnaudo:2026axe,Barrat:2026jfg}.}
\begin{equation}
    \int_0^\infty \mathrm{d}M^2\,
    \big[ \rho(M^2) - \rho_0(M^2) \big]
    =
    0\,,
    \label{eq:weight}
\end{equation}
which fixes $Z \sim 4\pi$~\cite{SM}.

\paragraph*{Step 3: weight from the absence of $x^{2n}\log(x)$.}
Likewise, a term $x^{2n}\log (x)$ would require $\Delta_{\mathcal{O}}=2\Delta_\sigma - 1 + 2n$, which is also absent from the spectrum for $n=1,2,3$ ($2.04$, $4.04$ and $6.04$).
Since $K_0(Mx) \supset -(Mx/2)^{2n} \log (x)/(n!)^2$, we have the additional conditions
\begin{equation}
    \int_0^\infty \mathrm{d}M^2\,
    M^{2n}
    \big[ \rho(M^2) - \rho_\text{as} (M^2) \big]
    =
    0\,,
    \label{eq:moments}
\end{equation}
where $\rho_\text{as}$ is the sum of the tails in Eq.~\eqref{eq:tails} and the integral should be understood as its finite part~\cite{SM}.
These moments are dominated by large masses: moving a weight $\delta w$ from the particle to a mass $M$ changes $G$ at short distances by about $-\delta w\log(M/m_\text{th})$, but the $n$-th moment by $\delta w\,M^{2n}$.
Since Eq.~\eqref{eq:rhoc} omits the leading tails below $M_L$, it violates the conditions $n=1,2$.
The weight $w$ at $M_w$, moved from the particle to preserve Eq.~\eqref{eq:weight}, restores them and is fixed by these two conditions~\cite{SM}.
It stands for continuum weight missed by Eq.~\eqref{eq:rhoc}, not for an additional physical state, and reduces the variation of $m_\text{th}$ between $M_L\beta=4$ and $2\pi$ from $2.2\%$ to $0.4\%$.
The condition $n=3$ cannot be met with a positive weight, but a possible completion obtained by depleting the leading tails between $M_L$ and $M_\text{UV}$ while keeping $\rho_c$ positive raises $m_\text{th}$ by only $0.9\%$ on average, which we include in the uncertainty~\cite{SM}.

\paragraph*{Step 4: thermal mass from the matching.}
With $Z$, $w$ and $M_w$ expressed through $m_\text{th}$, both sides share the same non-analytic powers and logarithms up to $x^4\log(x)$, and $m_\text{th}$ is fixed by their Taylor series.
We solve $G(x) = G_\text{OPE} (x)$ at each $x$ in the range $0.1 \le x/\beta \le 0.4$ (Fig.~\ref{fig:matching}).
The tails of $\epsilon$ and $T$ dominate, while $\epsilon'$ changes $m_\text{th}$ by $0.7\%$ and $1.6\%$ for the two data sets, and $C$ and $T'$ by $0.1\%$ and $0.2\%$.
The solution varies by $0.7\%$ and $1.2\%$ over the window of $x$, by $0.4\%$ and $0.2\%$ between $M_L\beta=4$ and $2\pi$, and by at most $0.04\%$ between $M_\text{UV}\beta = 8$ and $12$.
We find
\begin{equation}
    m_\text{th}\beta
    =
    \begin{cases}
        0.82(4) & \text{(data of Ref.~\cite{Iliesiu:2018zlz})},\\
        0.79(8) & \text{(data of Ref.~\cite{Barrat:2025wbi})}.
    \end{cases}
    \label{eq:result}
\end{equation}
For both sets of input data, the main source of uncertainty is the error of $a_\epsilon$ ($0.036$ and $0.078$).
Next come the spectral density near threshold ($0.010$ and $0.007$, estimated by moving the threshold from $3m_\text{th}$ to $5m_\text{th}$), the choice of $w$ ($0.007$ and $0.015$) and the condition $n=3$ ($0.007$ and $0.006$).
Other sources contribute at most $0.005$~\cite{SM}.
The uncertainty has been estimated by varying the parameters and does not represent a rigorous confidence interval over all positive densities.
The OPE data are the only numerical input, but the continuum model and its thresholds are additional assumptions.

\section{Comparison to Monte Carlo}
\label{sec:ComparisonToMonteCarlo}

We now compare our results in Eq.~\eqref{eq:result} to Monte Carlo estimates of the thermal mass.
We simulate the nearest-neighbor Ising model on the cubic lattice at criticality~\cite{Ferrenberg:2018zst} and use the Wolff algorithm~\cite{Wolff:1988uh} on periodic $\beta \times L \times L$ lattices with $\beta = 12, \dots ,40$ and $L = 12 \beta$~\cite{SM}.
Summing the spins over $\tau$ and $x_2$ gives the wall--wall correlator, which by Eq.~\eqref{eq:specG} is a sum of exponentials $e^{-M|x_1|}/M$ with positive weights.
Its effective mass decreases towards $m_\text{th}$ and reaches a plateau at $x_1 \sim \beta$, which we fit for $1.5 \le x_1/\beta \le 3$.
We extrapolate in $\beta^{-\omega}$, with $\omega = \Delta_{\epsilon'} - 3 \sim 0.83$, and allow for a $\beta^{-2}$ correction to account for cubic anisotropy and lattice artifacts.
With the present data, the two corrections are hard to separate, so we constrain the coefficient of the $\beta^{-2}$ term with a prior, i.e.\ we assume that it is comparable to its exactly known value in the $2d$ Ising model~\cite{SM}.
The same procedure in $2d$ gives $0.7853(15)$, against the exact value $\pi/4 \sim 0.7854$~\cite{SM}.
We find $m_\text{th}\beta=0.834(9)$, which differs from the estimates in Eq.~\eqref{eq:result} by $0.2\sigma$ and $0.6\sigma$.
The prior barely moves the central value but reduces the error bar: without it, the result would be $0.83(3)$.

Ref.~\cite{Matos:inprep} recently measured the screening mass from momentum-projected wall correlators on lattices up to $\beta = 64$, finding $m_\text{th}\beta = 0.8306(11)$.
It lies within $0.4\sigma$ of our lattice value and within $0.1\sigma$ and $0.5\sigma$ of our two estimates.
Ref.~\cite{Wei:inprep} measured the second-moment correlation length in the same geometry, finding $1.1967(13)\,\beta$, i.e.\ an inverse length $0.8357(9)/\beta$.
This quantity is expected to differ slightly from the pole mass but appears to be consistent with our results.

\section{Discussion}
\label{sec:Discussion}

In this Letter, we estimated the screening mass of the critical $3d$ Ising model from thermal OPE data.
We matched a positive spectral representation to the OPE through its non-analytic powers and sum rules.
Similarly to QCD sum rules~\cite{Shifman:1978bx,Shifman:1978by}, we infer a pole from an OPE, spectral moments and a pole-plus-continuum model.
Here, however, the OPE data come from the thermal bootstrap, and positivity holds in the static channel.
The moment conditions follow from the absence of operators at specific dimensions, as for the response-function sum rules of Ref.~\cite{Witczak-Krempa:2015pia} and the quasinormal-mode sum rules of Refs.~\cite{Arnaudo:2026axe,Barrat:2026jfg}.

\paragraph*{Precision and rigorous bounds.}
Our estimate is not a rigorous bound.
First, the $a_{\mathcal{O}}$ come from truncated bootstrap analyses, and the effect of omitted operators is estimated, not bounded.
With an error of $0.01$ on $a_\epsilon$, the tested model sensitivities would fix $m_\text{th}\beta$ to about $2\%$.
Conversely, our Monte Carlo value implies $a_\epsilon = 0.65(4)$.
This is consistent with both bootstrap determinations and $1.7\sigma$ below the lattice value $0.711(3)$ quoted in Ref.~\cite{Iliesiu:2018zlz}, where $\sigma$ includes the model sensitivities.
Ref.~\cite{Fitzpatrick:2026ldc} recently obtained $a_\epsilon = 0.74(2)$ and $a_T = 2.01(3)$ in our normalization, from Boltzmann sums over fuzzy-sphere data on $S^1_\beta \times S^2$, with errors reflecting the choice of fitting window.
With these values, and those of Ref.~\cite{Iliesiu:2018zlz} for $\epsilon'$, $C$ and $T'$, which Ref.~\cite{Fitzpatrick:2026ldc} does not determine, our method gives $m_\text{th}\beta = 0.79(2)$, similar to the estimate obtained with the data of Ref.~\cite{Barrat:2025wbi}.
It would be interesting to see whether the methods of Ref.~\cite{Fitzpatrick:2026ldc}, combined with bootstrap constraints, could reduce the uncertainty on $a_\epsilon$ and consequently on the thermal mass.

Second, the continuum below $M_\text{UV}$ is a model.
The dependence on $M_L$ and $M_\text{UV}$ is below $0.4\%$, but the density near threshold is not fixed.
We could instead allow an arbitrary $\rho \ge 0$, constrained by the tails, the sum rules and the OPE at several $x$.
Positivity of $\rho$ then excludes large values of $m_\text{th}$.
With rigorous OPE input and control of the spectral remainders, this would give an upper bound on $m_\text{th}$.
A rigorous lower bound, which remains an open problem, would need a new ingredient, such as a bound on $Z$, since a small weight at low $M$ is invisible at short distances.
The solvable thermal CFTs considered in the Supplemental Material ($2d$ Ising, large-$N$ $\mathrm{O}(N)$, holography) lack an isolated particle followed by a three-particle continuum, and thus test the method only in part.
In $3d$, the lattice effective mass at $x \lesssim \beta$ is compatible with thresholds $3m_\text{th}$--$5m_\text{th}$ and prefers them to densities enhanced near threshold, although modest enhancements remain compatible~\cite{SM}.
Higher statistics or an improved action~\cite{Hasenbusch:2010hkh} would sharpen this test.

\paragraph*{Other targets.}
The construction can in principle be applied to other Matsubara modes and operators, such as $\epsilon$.
With the spectrum adapted, it also applies to other thermal CFTs: $\mathrm{O}(N)$ models, theories with fermions, holographic theories~\cite{Fitzpatrick:2019zqz,Alday:2020eua} and conformal defects~\cite{Barrat:2024aoa,Li:2026udh,Artico:2026rye,Barrat:2026ozj}.
In real time, where the long-distance data are the quasinormal modes, a similar matching could complement the real-time thermal bootstrap, which relates them to the thermal OPE~\cite{Arnaudo:2026axe,Barrat:2026jfg} (see also Refs.~\cite{Dodelson:2023vrw,Grozdanov:2024wgo}).
On $S^1_\beta \times S^2$, this method could relate the spectrum on the sphere to thermal one-point functions~\cite{Buric:2024kxo} and predict, for instance, the free energy of the $3d$ Ising model~\cite{Benjamin:2023qsc}, complementing the direct Boltzmann sums of Ref.~\cite{Fitzpatrick:2026ldc} and the large-$N$ results of Ref.~\cite{David:2024pir}.

\bigskip

\paragraph*{Note added.}
The submission of this paper was coordinated with related work~\cite{Matos:inprep,Wei:inprep}.

\bigskip

\paragraph*{Acknowledgments.}
I am immensely indebted to Deniz Bozkurt, Enrico Marchetto, Alessio Miscioscia and Elli Pomoni.
Our collaborations over the past years directly inspired this work, and their comments on the draft were invaluable.
I thank Jos\'e Matos, Subir Sachdev, Anders W. Sandvik, Julia Wei and Norman Yao for sharing their results prior to publication.
I also thank Simone Giombi, Benjamin Withers and Konstantin Zarembo for useful discussions, as well as Charlotte Kristjansen and the Niels Bohr Institute for hospitality during the time this work was developed.
Artificial intelligence tools were used to write and run analysis code.
All reported results have been independently verified by the author.
I am funded by the Deutsche Forschungsgemeinschaft (DFG, German Research Foundation) -- Projektnummer 570367913.
I acknowledge free access to Google Antigravity granted through Google's program for scientists, ``Accelerate scientific workflows in Google Antigravity''.

\bibliography{apssamp}

\input{SM}

\end{document}

%% file: SM.tex
\clearpage
\onecolumngrid
\setcounter{equation}{0}
\setcounter{figure}{0}
\setcounter{table}{0}
\renewcommand{\theequation}{S\arabic{equation}}
\renewcommand{\thefigure}{S\arabic{figure}}
\renewcommand{\thetable}{S\arabic{table}}

\begin{center}
    {\large\textbf{Supplemental Material}}
\end{center}

We provide here the derivations behind the main text (Sec.~A), the estimate of the uncertainty of the bootstrap result (Sec.~B), tests of the method in solvable theories (Sec.~C) and details on the Monte Carlo simulations (Sec.~D).
We set $\beta=1$ unless stated otherwise.

\section*{A. Derivations}

\subsection*{A.1 Thermal zero mode and spectral representation}
We show here how to derive Eq.~\eqref{eq:specG} of the main text.
We quantize the theory on $S^1_\beta \times \mathbb{R}^2$ with $x_1$ as Euclidean time.
The spatial slice is then $S^1_\beta \times \mathbb{R}$, and the thermal state becomes the vacuum $|\Omega\rangle$.
The states $|\alpha,n,p\rangle$ carry a momentum $2\pi n$ along the circle ($n \in \mathbb{Z}$) and a momentum $p$ along $x_2$.
Since rotations of the $(x_1,x_2)$ plane are Lorentz transformations, the states at fixed $n$ have a mass $M_\alpha$ and an energy $E=\sqrt{p^2+M_\alpha^2}$.
For $x_1>0$, we insert a complete set of states into Eq.~\eqref{eq:g} and use $\int \frac{\mathrm{d}p}{2\pi} \frac{e^{ipx_2-Ex_1}}{2E} = \frac{1}{2\pi} K_0 \big( M\sqrt{x_1^2+x_2^2} \big)$.
This gives
\begin{equation}
    g(\tau,x)
    =
    \sum_{n\in\mathbb{Z}} e^{2\pi i n\tau} \int_0^\infty \mathrm{d}M^2\, \rho^{(n)}(M^2)\, K_0(Mx)\,,
    \qquad
    \rho^{(n)}(M^2)
    =
    \frac{1}{2\pi} \sum_\alpha \delta(M^2-M_\alpha^2)\, \big| \langle \alpha,n | \sigma(0) | \Omega \rangle \big|^2 \geq 0\,.
    \label{eq:SKK}
\end{equation}
The vacuum does not contribute since $\langle \sigma \rangle = 0$, and each Matsubara mode of $g$ has its own positive spectral density.
Averaging over $\tau$ removes all modes with $n\neq0$ and gives Eq.~\eqref{eq:specG} with $\rho=\rho^{(0)}$.
The densities $\rho^{(n\neq0)}$ contain the screening masses of states with non-zero momentum along the circle.

\subsection*{A.2 GFF resummation}
We now discuss how to derive Eq.~\eqref{eq:Gope}.
The starting point is the GFF correlator, i.e.\ the sum over images $g_\text{GFF}(\tau,x) = \sum_{m\in\mathbb{Z}} [(\tau+m)^2+x^2]^{-\Delta_\sigma}$.
Its zero mode is obtained by unfolding the sum over images into an integral over the whole line,
\begin{equation}
    G_\text{GFF}(x)
    =
    \int_0^1 \mathrm{d}\tau \sum_{m\in\mathbb{Z}} \frac{1}{[(\tau+m)^2+x^2]^{\Delta_\sigma}}
    =
    \int_{-\infty}^{\infty} \frac{\mathrm{d}\tau}{(\tau^2+x^2)^{\Delta_\sigma}}
    =
    B \big( \tfrac{1}{2}, \Delta_\sigma-\tfrac{1}{2} \big)\, x^{1-2\Delta_\sigma}\,,
\end{equation}
which is Eq.~\eqref{eq:gff}.
The integral converges since $\Delta_\sigma>\frac{1}{2}$.

Expanding the images with $m\neq0$ at small $r$, the GFF correlator admits the following expansion,
\begin{equation}
    g_\text{GFF}(\tau,x)
    =
    r^{-2\Delta_\sigma}
    +
    \sum_{j=0,2,4,\dots} 2\, \zeta(2\Delta_\sigma+j)\, r^j\, C^{(\Delta_\sigma)}_j(\tau/r)\,,
    \qquad
    r<1\,,
\end{equation}
with $C^{(\lambda)}_j$ the Gegenbauer polynomials.
The first term corresponds to the identity.
The second term contains the double twists: expanding $C^{(\Delta_\sigma)}_j$ in Legendre polynomials and comparing with Eq.~\eqref{eq:ope}, the term $j=2n+J$ gives the double twist $[\sigma\sigma]_{n,J}$, of dimension $2\Delta_\sigma+2n+J$ and even spin $J\le j$, with a coefficient $a^\text{GFF}_{n,J}$.
For the double twists replaced below, $a^\text{GFF}_{0,2} = 2.507$, $a^\text{GFF}_{0,4} = 2.200$ and $a^\text{GFF}_{1,2} = 0.0284$.

We now correct this spectrum to approach the one of the $3d$ Ising theory.
The scalar double twists, of dimensions $2\Delta_\sigma+2n \sim 1.04$, $3.04$, $5.04,\dots$, have no counterpart in the Ising spectrum, whose lightest $\mathbb{Z}_2$-even scalars are $\epsilon$ and $\epsilon'$.
We subtract all of them through $S(r) = \sum_{n\ge0} a^\text{GFF}_{n,0}\, r^{2n}$, which converges for $r<1$.
Meanwhile, the double twists $(n,J)=(0,2)$, $(0,4)$ and $(1,2)$ are replaced by $T$, $C$ and $T'$.
This is achieved by subtracting $a^\text{GFF}_{n,J} I_{n,J}(x)$, with $I_{n,J}(x) = 2\int_0^{1/2} \mathrm{d}\tau\, r^{2n+J} P_J(\tau/r)$, and adding $a_\mathcal{O} I_\mathcal{O}(x)$.
The functions $I_{n,J}$ are polynomials in $x^2$, for instance $I_{0,2} = \frac{1}{12}-\frac{x^2}{2}$.
All other double twists keep their GFF dimensions and coefficients.
This gives Eq.~\eqref{eq:Gope}.

\subsection*{A.3 Spectral tails (step 1)}
We discuss here how to obtain the tails of Eq.~\eqref{eq:tails} from the OPE, and where they can be trusted, which leads to the continuum of Eq.~\eqref{eq:rhoc}.
Eq.~\eqref{eq:mellin} follows from $\int_0^\infty \mathrm{d}u\, u^{\mu-1} K_0(u) = 2^{\mu-2}\Gamma(\mu/2)^2$ with $u=Mx$ and $\mu=2s-1$.
It holds for $s>\frac{1}{2}$, and defines the integral by analytic continuation otherwise.

The non-analytic term in Eq.~\eqref{eq:nonan} of each operator is obtained by extending the $\tau$ integral to the whole line.
For a scalar, we define
\begin{equation}
    k(s)
    =
    \int_{-\infty}^\infty \frac{\mathrm{d}t}{(t^2+1)^{s}}
    =
    \frac{\sqrt{\pi}\, \Gamma(s-\frac{1}{2})}{\Gamma(s)}\,.
\end{equation}
For $J=2,4$ we use $r^2 P_2(\tau/r) = r^2-\frac{3}{2}x^2$ and $r^4 P_4(\tau/r) = r^4-5x^2r^2+\frac{35}{8}x^4$, so that the integral in Eq.~\eqref{eq:nonan} is $k(s)-\frac{3}{2}k(s+1)$ and $k(s)-5k(s+1)+\frac{35}{8}k(s+2)$, respectively.
Dividing by $4^{s_\mathcal{O}-1}\Gamma(s_\mathcal{O}-\frac{1}{2})^2$ gives the coefficients $c_\mathcal{O}$ of Eq.~\eqref{eq:tails}.
For the identity, $k(\Delta_\sigma) = B(\frac{1}{2},\Delta_\sigma-\frac{1}{2})$ and $c_\text{UV}=0.0370$.
The tails decay as $\rho \propto M^{2s_\mathcal{O}-3}$, i.e.\ as $M^{-1.96}$ for the identity, and as $M^{-3.38}$, $M^{-4.96}$, $M^{-5.79}$, $M^{-6.99}$ and $M^{-7.47}$ for $\epsilon$, $T$, $\epsilon'$, $C$ and $T'$.
They agree to working precision with the large-momentum behavior of the Fourier transform of each OPE term, computed as in Refs.~\cite{Manenti:2019wxs,Barrat:2026jfg}.

Meanwhile, analytic terms produce no tail.
This applies to the GFF double twists, which are polynomials in $\tau$ and $x$, and to $S(r)$, a power series in $r^2=\tau^2+x^2$.
The Ising double twists, whose dimensions and coefficients differ from the GFF values, do produce tails.
Since the integral in Eq.~\eqref{eq:nonan} vanishes at $\Delta=2\Delta_\sigma+2n+J$, the associated coefficients are proportional to the anomalous dimensions (for small anomalous dimensions).
For even $J$, with $P_J(u)=\sum_j p_j u^j$ and $\tau^2=r^2-x^2$, the integral in Eq.~\eqref{eq:nonan} is $\sum_j p_j \sum_{k\le j/2} \binom{j/2}{k} (-1)^k k(s+k)$, which reduces to the expressions above for $J\le4$.

Eq.~\eqref{eq:tails} is an asymptotic expansion.
It gives the power-law part of $\rho$ as $M\to\infty$, assuming that $\rho$ has such an expansion, and uses the Mellin transform in Eq.~\eqref{eq:mellin} term by term.
At fixed $M$, its terms first decrease with $\Delta_\mathcal{O}$ and then grow, because the coefficients $c_\mathcal{O}$ grow factorially with the dimension (Table~\ref{tab:Sasym}).
At $M\beta=4$, the terms of $\epsilon$, $T$ and $\epsilon'$ decrease, but those of $C$ and $T'$ are already larger than the $\epsilon'$ term, and the double twists at $\Delta\sim7$ and $9$ reach $1$ and $10$ times $\rho_0$.
At $M\beta=10$, all terms beyond $T$ are below $1\%$ of $\rho_0$ up to $\Delta\sim11.5$.
Beyond, they grow again, and $[\sigma\sigma]_0$ at $J=12$ ($\Delta=13.03$) reaches $-2.8\%$.
This motivates the continuum of Eq.~\eqref{eq:rhoc}: the full retained expansion above $M_\text{UV}=10/\beta$, only its leading terms ($\epsilon$, $T$, $\epsilon'$) between $M_L$ and $M_\text{UV}$, with $M_L\beta=4$ or $2\pi$, and none below $M_L$.

\begin{table}[t]
    \caption{Terms of the asymptotic expansion in Eq.~\eqref{eq:tails}, divided by $\rho_0$, at three masses (IKS data, double twists with the dimensions of Ref.~\cite{Simmons-Duffin:2016wlq} and the coefficients of Sec.~B.2).}
    \label{tab:Sasym}
    \begin{ruledtabular}
        \begin{tabular}{lcccc}
            operator & $\Delta$ & $M\beta=4$ & $2\pi$ & $10$\\ \hline
            $\epsilon$ & 1.413 & $0.92$ & $0.49$ & $0.25$\\
            $T$ & 3 & $0.22$ & $0.056$ & $0.014$\\
            $\epsilon'$ & 3.830 & $0.077$ & $0.014$ & $0.0023$\\
            $C$ & 5.023 & $-0.24$ & $-0.025$ & $-0.0024$\\
            $T'$ & 5.509 & $-0.18$ & $-0.015$ & $-0.0012$\\
            $[\epsilon\epsilon]_0$, $J=4$ & 6.421 & $0.061$ & $0.0033$ & $0.0002$\\
            $[\sigma\sigma]_0$, $J=6$ & 7.028 & $1.05$ & $0.044$ & $0.0017$\\
            $[\sigma\sigma]_1$, $J=4$ & 7.386 & $0.74$ & $0.026$ & $0.0008$\\
            $[\epsilon\epsilon]_0$, $J=6$ & 8.496 & $-0.85$ & $-0.018$ & $-0.0004$\\
            $[\sigma\sigma]_0$, $J=8$ & 9.031 & $-10$ & $-0.17$ & $-0.0026$\\
            $[\sigma\sigma]_1$, $J=6$ & 9.320 & $-6.4$ & $-0.095$ & $-0.0013$\\
            $[\sigma\sigma]_0$, $J=10$ & 11.03 & $169$ & $1.16$ & $0.0069$
        \end{tabular}
    \end{ruledtabular}
\end{table}

\subsection*{A.4 Total spectral weight and residue (step 2)}
We show here how the absence of a $\log(x)$ term in the OPE leads to Eq.~\eqref{eq:weight}, and how this condition fixes $Z$ in step 2 of the main text.
At small argument, $K_0(z) = -\log(z/2)-\gamma_E+O(z^2\log(z))$.
The thermal part of the density, $\rho-\rho_0$, decays at large $M$ at least as the tail of $\epsilon$, $(M^2)^{s_\epsilon-3/2}=(M^2)^{-1.69}$.
Its integral therefore converges, and
\begin{equation}
    G(x)-G_\text{GFF}(x)
    =
    \int_0^\infty \mathrm{d}M^2\, \big[ \rho(M^2)-\rho_0(M^2) \big] K_0(Mx)
    =
    -\log(x) \int_0^\infty \mathrm{d}M^2\, \big[ \rho(M^2)-\rho_0(M^2) \big] + O(x^0)\,.
\end{equation}
On the OPE side, $G_\text{OPE}-G_\text{GFF}$ consists of a Taylor series and of the powers $x^{1+\Delta_\mathcal{O}-2\Delta_\sigma}$.
A term $\log(x)$ would require $\Delta_\mathcal{O}=2\Delta_\sigma-1\sim0.04$, below the unitarity bound $\Delta\ge\frac{1}{2}$ for scalars in three dimensions.
The coefficient of $\log(x)$ therefore vanishes, which is Eq.~\eqref{eq:weight}.

With the Ansatz in Eq.~\eqref{eq:ansatz} and the continuum in Eq.~\eqref{eq:rhoc}, Eq.~\eqref{eq:weight} gives the residue in closed form,
\begin{equation}
    \frac{Z}{2\pi}
    =
    \frac{c_\text{UV}\, (3m_\text{th})^{2\Delta_\sigma-1}}{\Delta_\sigma-\frac{1}{2}}
    +
    \sum_{\mathcal{O}} \frac{c_\mathcal{O}\, M_\mathcal{O}^{2s_\mathcal{O}-1}}{s_\mathcal{O}-\frac{1}{2}}
    -
    w\,.
    \label{eq:SZ}
\end{equation}
The first term is the weight carried by the $T=0$ continuum below $3m_\text{th}$.
It is large because $\Delta_\sigma-\frac{1}{2}\sim0.018$.
The other terms show the suppression of the thermal tails by the scale at which they start.
For the central values, $Z/2\pi=2.04$ and $2.05$ at $M_L\beta=4$ and $2\pi$.

\subsection*{A.5 Higher sum rules and the weight $w$ (step 3)}
In this section, we discuss the conditions on the higher moments of $\rho$, and how they fix the weight $w$ at $M_w$ in step 3 of the main text.
Since $K_0(z) = -\big[\log(z/2)+\gamma_E\big] I_0(z)+\dots$ with $I_0(z)=\sum_n (z/2)^{2n}/(n!)^2$, a term $x^{2n}\log(x)$ in $G$ has the coefficient $-B_n/\big[4^n(n!)^2\big]$, where
\begin{align}
    B_n
    &=
    \text{FP}\!\int_0^\infty \mathrm{d}M^2\, M^{2n} \big[ \rho(M^2)-\rho_\text{as}(M^2) \big]
    =
    \frac{Z}{2\pi}\, m_\text{th}^{2n} + \int_{9m_\text{th}^2}^{M_\text{UV}^2} \mathrm{d}M^2\, M^{2n} \rho_c + w\, M_w^{2n} - Q_n\,,
    \label{eq:SBn}\\
    Q_n
    &=
    \frac{c_\text{UV} M_\text{UV}^{2\Delta_\sigma-1+2n}}{\Delta_\sigma-\frac{1}{2}+n}
    +
    \sum_\mathcal{O} \frac{c_\mathcal{O} M_\text{UV}^{2s_\mathcal{O}-1+2n}}{s_\mathcal{O}-\frac{1}{2}+n}\,.
    \nonumber
\end{align}
The tails produce only pure powers of $x$, by Eq.~\eqref{eq:mellin}, so only the deviations of $\rho$ from them produce logarithms.
$Q_n$ is the integral of the tails over $[0,M_\text{UV}^2]$.
Since the tails are not integrable at $M=0$, it is defined by analytic continuation in the powers, which is the meaning of the finite part (FP).
At large $M$, the integral converges if $\rho-\rho_\text{as}$ decays faster than $(M^2)^{-n-1}$, i.e.\ if all operators with $\Delta_\mathcal{O}<2\Delta_\sigma-1+2n$ are in $\rho_\text{as}$.
This holds for $n\le3$, since the lowest omitted operator, $[\epsilon\epsilon]_0$ at $J=4$, has $\Delta=6.42$.
On the OPE side, $x^{2n}\log(x)$ would require an operator at $\Delta_\mathcal{O}=2\Delta_\sigma-1+2n$, i.e.\ at $2.04$, $4.04$ or $6.04$.
There is none in Table~\ref{tab:data} or Sec.~B.2, so $B_1=B_2=B_3=0$ in addition to $B_0=0$.

Without the weight ($w=0$), the model violates these conditions.
For the IKS data, $B_1=-0.34$ and $B_2=-21$ at $M_L=4$, and $B_1=-0.98$ and $B_2=-40$ at $M_L=2\pi$.
The deficit comes from the leading tails, which the model removes below $M_L$.

\begin{table}[t]
    \caption{Error budget of $m_\text{th}\beta$ for the two sets of OPE data.}
    \label{tab:Sbudget}
    \begin{ruledtabular}
        \begin{tabular}{lcc}
            source & IKS~\cite{Iliesiu:2018zlz} & BMMP~\cite{Barrat:2025wbi}\\ \hline
            $a_\epsilon$ & 0.036 & 0.078\\
            $a_T$ & 0.0003 & 0.0010\\
            $a_{\epsilon'}$ & 0.0005 & 0.0007\\
            $a_C$, $a_{T'}$ & 0.0005, 0.0001 & 0.0005, $<0.0001$\\
            density near threshold ($3m_\text{th}\to5m_\text{th}$) & 0.010 & 0.007\\
            choice of the weight $w$ & 0.007 & 0.015\\
            $B_3=0$ imposed & 0.007 & 0.006\\
            truncation between $M_L$ and $M_\text{UV}$ & 0.0006 & 0.0005\\
            $M_L$ ($4\to2\pi$), $M_\text{UV}$ ($8\to12$) & 0.002, $<0.0001$ & 0.0007, 0.0002\\
            residual dependence on $x$ & 0.003 & 0.005\\ \hline
            total & 0.039 & 0.081\\
            $m_\text{th}\beta$ & 0.825 & 0.786
        \end{tabular}
    \end{ruledtabular}
\end{table}

The higher moments are dominated by large masses.
Moving a weight $\delta w$ from the particle to a mass $M$ keeps $B_0=0$, changes $B_n$ by $\delta w\,(M^{2n}-m_\text{th}^{2n})$ and $G$ by $\delta w\,[K_0(Mx)-K_0(m_\text{th} x)]$.
At $x=0.1$, the solution then changes by $\partial m_\text{th}/\partial B_1=-0.082$, $-0.042$, $-0.022$ and $-0.007$ for $M=2.5$, $4$, $6$ and $12$.
Restoring $B_1=0$ near threshold would therefore lower $m_\text{th}\beta$ by $0.03$--$0.08$, and near $M=6$ by $0.01$--$0.02$.
Since the lattice disfavors additional weight near threshold (Sec.~B.4), we instead restore $B_1=B_2=0$ with a positive weight $w$ at $M_w$, moved from the particle.
With $B^{(0)}_n$ the moments without it, the two conditions give
\begin{equation}
    M_w^2
    =
    \frac{B^{(0)}_2}{B^{(0)}_1}-m_\text{th}^2\,,
    \qquad
    w
    =
    -\frac{B^{(0)}_1}{M_w^2-m_\text{th}^2}\,,
    \qquad
    \frac{Z}{2\pi}
    =
    \frac{Z^{(0)}}{2\pi}-w\,.
\end{equation}
We check at every solution that $w\ge0$, $Z\ge0$, $M_w\ge3m_\text{th}$ and that the continuum is positive.
Variations that fail this check are excluded from the error budget.
For the IKS data at $x=0.2$, $w=0.006$ at $M_w=7.7$ for $M_L=4$, and $w=0.029$ at $M_w=6.1$ for $M_L=2\pi$.
At $x=0.1$, this lowers $m_\text{th}\beta$ by $0.005$ and $0.022$, respectively, and over the window it reduces the dependence on $M_L$ from $0.018$ to $0.003$.
Other choices of the weight (a log-normal bump, two weights at $M=6$ and $12$, or a single weight at $M=5$ or $10$ imposing only $B_1=0$) shift $m_\text{th}\beta$ by at most $0.007$ for the IKS data and $0.015$ for the BMMP data.
We take the largest admissible shift as the uncertainty from the choice of the weight.

\begin{table}[t]
    \caption{Shift of $m_\text{th}\beta$ when the GFF towers are replaced by the Ising spectrum above $T'$. For $\epsilon''$, $T''$ and $\epsilon'''$, whose thermal coefficients are unknown, the shift for $a_\mathcal{O}=0.2$ is divided by $0.2$. The last column gives the largest shift in the window $0.1\le x\le0.4$.}
    \label{tab:Stowers}
    \begin{ruledtabular}
        \begin{tabular}{llcc}
            operators & change & average & largest in window\\ \hline
            $[\sigma\sigma]_0$, $6\le J\le24$ & GFF $\to$ dimensions and coefficients & $+2.1\times10^{-4}$ & $2.9\times10^{-4}$\\
            $[\sigma\sigma]_1$, $4\le J\le20$ & GFF $\to$ dimensions and coefficients & $+2.1\times10^{-4}$ & $4.5\times10^{-4}$\\
            $[\epsilon\epsilon]_0$, $4\le J\le20$ & added & $+2.6\times10^{-5}$ & $9.3\times10^{-5}$\\
            $\epsilon''$ ($\Delta=6.896$) & added, per unit $a_\mathcal{O}$ & $-5.7\times10^{-3}$ & $1.0\times10^{-2}$\\
            $T''$ ($\Delta=7.076$) & added, per unit $a_\mathcal{O}$ & $-1.3\times10^{-3}$ & $1.7\times10^{-3}$\\
            $\epsilon'''$ ($\Delta=7.254$) & added, per unit $a_\mathcal{O}$ & $-4.7\times10^{-3}$ & $8.3\times10^{-3}$
        \end{tabular}
    \end{ruledtabular}
\end{table}

\begin{table}[t]
    \caption{Coefficients of $[\sigma\sigma]_0$: values plotted at spin $J$ in Fig.~4 of Ref.~\cite{Iliesiu:2018zlz}, and the values of its Fig.~12 at spins $J$ and $J+4$, combined as in its Eq.~(4.47).}
    \label{tab:Sextract}
    \begin{ruledtabular}
        \begin{tabular}{lccccccccc}
            $J$ (plotted) & 4 & 6 & 8 & 10 & 12 & 14 & 16 & 18 & 20\\ \hline
            Fig.~4 & 2.0798 & 2.1001 & 2.1149 & 2.1265 & 2.1359 & 2.1440 & 2.1509 & 2.1569 & 2.1623\\
            Fig.~12 at $J$ & 1.9861 & 2.0456 & 2.0775 & 2.0982 & 2.1133 & 2.1250 & 2.1347 & 2.1428 & 2.1498\\
            Fig.~12 at $J+4$ & 2.0775 & 2.0982 & 2.1133 & 2.1250 & 2.1347 & 2.1428 & 2.1498 & -- & --
        \end{tabular}
    \end{ruledtabular}
\end{table}

The condition $B_3=0$ cannot be imposed in the same way.
The model gives $B_3=+1.2\times10^3$ to $+1.5\times10^3$ ($7$--$8\%$ of $Q_3$), and adding positive weight only increases $B_3$.
A completion therefore requires removing weight at large $M$.
Such a positive completion, with the tails retained above $M_\text{UV}$, does not exist for $M_\text{UV}\beta\le2\pi$, where $Q_0,\dots,Q_3$ are not moments of a positive measure, but it exists at $M_\text{UV}\beta=10$.
At $M_\text{UV}=10$, we rescale the leading tails between $M_L$ and $M_\text{UV}$ by a factor $1+\kappa$, with $\kappa$ fixed by $B_3=0$.
The depletion is large ($\kappa=-1.7$ and $-2.5$ for $M_L=4$ and $2\pi$), but the continuum stays positive and the solution rises only by $0.007$ on average, i.e.\ $0.9\%$.
Positivity of this completion is checked at the central inputs only, and its short-distance lattice profile is as compatible as that of the model (Sec.~B.4).
We include this shift in the error budget.

\section*{B. Estimation of the uncertainty}
In this appendix, we explain how the uncertainty of our estimate is obtained.
We give the error budget (Sec.~B.1), and discuss the omitted operators (Sec.~B.2), the density near threshold (Sec.~B.3) and its test on the lattice (Sec.~B.4).

\subsection*{B.1 Error budget}
We now discuss the different sources of uncertainty entering our estimate.
The final result provided in Eq.~\eqref{eq:result} is the mean of the solutions of $G(x)=G_\text{OPE}(x)$ over $M_L\in\{4,2\pi\}$ and $x\in\{0.1,0.2,0.3,0.4\}$, at $M_\text{UV}=10$.
For each source of uncertainty, we vary one input and record the shift of the solution, averaged over $x\in\{0.1,0.4\}$ and over the two values of $M_L$.
The inputs are the following:
\begin{itemize}
    \item the coefficients $a_\epsilon$, $a_T$ and $a_{\epsilon'}$, shifted by their errors in both directions (see Table~\ref{tab:data}), keeping the larger shift;
    \item $a_C$, replaced by its GFF value $a^\text{GFF}_{0,4}=2.20$, and $a_{T'}$, shifted by $+0.05$;
    \item the density near threshold, through a shift of the continuum threshold from $3m_\text{th}$ to $5m_\text{th}$ (Sec.~B.3);
    \item the choice of the weight $w$, through the alternatives of Sec.~A.5;
    \item the condition $B_3=0$, through the completion of Sec.~A.5;
    \item the truncation between $M_L$ and $M_\text{UV}$, by keeping the tails of $C$ and $T'$ there;
    \item $M_L$ and $M_\text{UV}$, through half the difference between $M_L=4$ and $2\pi$, and between $M_\text{UV}=8$ and $12$;
    \item the residual dependence on $x$, through half the spread of the solution over the window.
\end{itemize}
The shifts are listed in Table~\ref{tab:Sbudget} and added in quadrature.
The corrections to the GFF towers and the next operators (Sec.~B.2) are at most $3\times10^{-3}$ and do not change the totals.

\subsection*{B.2 Corrections to the GFF towers}
We show here that approximating the double twists by GFF towers has a negligible effect on our estimate.
To this end, we replace the GFF towers above $T'$ by the Ising spectrum, with the dimensions of Ref.~\cite{Simmons-Duffin:2016wlq} and the thermal coefficients of Fig.~4 of Ref.~\cite{Iliesiu:2018zlz}.
Each change enters both sides of the matching.
On the OPE side, the Ising term replaces its GFF counterpart.
On the spectral side, the operators with $\Delta\le13.5$ add their tails above $M_\text{UV}$ and their contributions to the sum rules, and we solve again for $m_\text{th}$ and $w$.
The operators $\epsilon''$, $T''$ and $\epsilon'''$ have unknown thermal coefficients.
We add them with $a_\mathcal{O}=0.2$ and divide the shift by $0.2$.
The results are given in Table~\ref{tab:Stowers}.

The known families change $m_\text{th}\beta$ by $4\times10^{-4}$ in total, and by at most $5\times10^{-4}$ anywhere in the window.
This is small although their individual deviations from the GFF are not, as the coefficients of $[\sigma\sigma]_1$ are five times their GFF values.
The reason is that these operators enter the OPE as $r^{\Delta-2\Delta_\sigma}$ with $\Delta-2\Delta_\sigma\ge5.4$, and that their tails at $M_\text{UV}$ are below $1\%$ of $\rho_0$ (Table~\ref{tab:Sasym}).
This is also why we use the full expansion only above $M_\text{UV}=10$.
At $M_\text{UV}=4$, the double twists near $\Delta=7$ alone would shift $m_\text{th}\beta$ by $-0.005$, and those near $\Delta=9$ would make the density negative.
The operators $\epsilon''$, $T''$ and $\epsilon'''$ give the largest contributions.
If their coefficients are bounded by $0.2$, as $a_{\epsilon'}$ and $a_{T'}$, they change the averaged estimate by at most $2.3\times10^{-3}$, and by at most $4\times10^{-3}$ at $x=0.4$.

For the family $[\sigma\sigma]_0$, the thermal coefficients require some care.
Table~\ref{tab:Sextract} compares the values plotted in Fig.~4 of Ref.~\cite{Iliesiu:2018zlz} with those obtained from its Fig.~12 through its Eq.~(4.47).
The plotted points agree with the latter to $0.1\%$ when shifted by four units of spin, and differ by up to $5\%$ otherwise.
This suggests that the points of Fig.~4 are shifted in spin, and we use them at spin $J+4$.
At $J=4$, this gives $a_C=1.99$, whose uncertainty is covered by the variation to the GFF value in Table~\ref{tab:Sbudget}.
No such shift is seen for $[\sigma\sigma]_1$.
Extrapolating its points to $T'$ gives $a_{T'}=0.186$, consistent with the value $0.1865$ plotted at $J=2$, and we therefore use $a_{T'}=0.19$.

\subsection*{B.3 Density near threshold}
In this section, we estimate the uncertainty due to the unknown density just above threshold.
Within the spectrum assumed in the main text, the threshold $3m_\text{th}$ follows from kinematics, since two-particle states are $\mathbb{Z}_2$-even.
What is not known is the size of the density just above it, which the model sets equal to $\rho_0$.
A continuum carrying less weight there behaves as if it started higher.
We therefore move the threshold to $\alpha m_\text{th}$, keeping everything else fixed (Table~\ref{tab:Sthr}).

\begin{table}[t]
    \caption{Solution $m_\text{th}\beta$ for different continuum thresholds (IKS data, all operators, weight $w$ from the sum rules). When the threshold lies above $M_L$, the leading tails start at the threshold. The first two columns are at $M_L=4$, and the last column averages over $M_L\in\{4,2\pi\}$ and $x\in\{0.1,0.4\}$.}
    \label{tab:Sthr}
    \begin{ruledtabular}
        \begin{tabular}{lccc}
            threshold & $x=0.1$ & $x=0.4$ & average\\ \hline
            $3m_\text{th}$ & 0.825 & 0.820 & 0.824\\
            $4m_\text{th}$ & 0.832 & 0.826 & 0.830\\
            $5m_\text{th}$ & 0.837 & 0.830 & 0.834\\
            $6m_\text{th}$ & 0.838 & 0.831 & 0.835
        \end{tabular}
    \end{ruledtabular}
\end{table}

Moving the threshold from $3m_\text{th}$ to $5m_\text{th}$ raises $m_\text{th}\beta$ by $0.010$.
The effect saturates beyond, since the weight $w$, fixed by the sum rules, compensates part of the change.
Meanwhile, the variation over the window grows only from $0.005$ to $0.007$.
The flatness in $x$ therefore cannot distinguish the two thresholds, as also illustrated by the $2d$ test of Sec.~C.1.
We take the shift $3m_\text{th}\to5m_\text{th}$ as the uncertainty, and test the density near threshold on the lattice in Sec.~B.4.

\subsection*{B.4 Lattice test of the continuum}
We now test the continuum model directly on the lattice.
Integrating Eq.~\eqref{eq:specG} over $x_2$ gives the wall--wall correlator of Sec.~D,
\begin{equation}
    W(x_1)
    =
    \pi \int_0^\infty \mathrm{d}M^2\, \rho(M^2)\, \frac{e^{-M|x_1|}}{M}\,.
\end{equation}
Its effective mass $m_\text{eff}=-\partial_{x_1}\log(W)$ decreases towards $m_\text{th}$, and its excess at $x_1\lesssim\beta$ measures the weight of the continuum.
To remove the uncertainty of the plateau, we use the difference $D(x)=m_\text{eff}(x)-m_\text{eff}(\beta)$, computed within each ensemble.
We use the ensembles $\beta=16$, $24$, $32$ and $40$, and extrapolate each point to the continuum in $\beta^{-2}$ or $\beta^{-\omega}$.
The model curves follow from the spectral density of the main text, with the IKS data and $m_\text{th}$ from the matching at $x=0.2$.

\begin{figure}[t]
    \centering
    \includegraphics[width=0.5\textwidth]{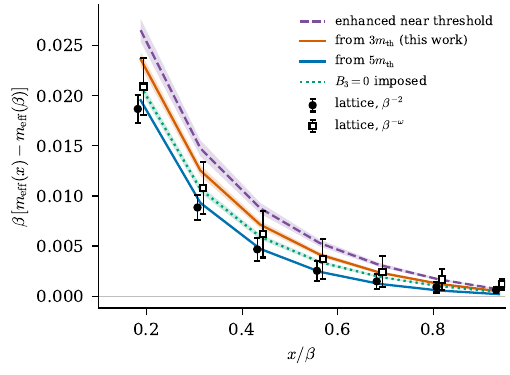}
    \caption{Excess effective mass $D(x)=m_\text{eff}(x)-m_\text{eff}(\beta)$ of the wall--wall correlator.
    Points: lattice, extrapolated to the continuum in $\beta^{-2}$ (filled) and $\beta^{-\omega}$ (open), with error bars from the diagonal of the covariance.
    Curves: the model of the main text with the continuum from $3m_\text{th}$ (this work) and from $5m_\text{th}$, the completion with $B_3=0$ (Sec.~A.5) and a density enhanced near threshold, $\rho_0(1+e^{-(M-3m_\text{th})\beta})$.
    Bands: $M_L\beta=4$ and $2\pi$.}
    \label{fig:Scont}
\end{figure}

Figure~\ref{fig:Scont} compares the two.
Since neighboring points are strongly correlated, we use the full covariance, estimated by jackknife and shrunk towards its diagonal.
For the six points with $x\ge0.25\beta$, the model of the main text gives $\chi^2=3$ with the extrapolation in $\beta^{-\omega}$, and $8$--$13$ in $\beta^{-2}$.
Thresholds $4m_\text{th}$ and $5m_\text{th}$, as well as the completion with $B_3=0$ of Sec.~A.5, give $\chi^2=3$--$5$ in both cases.
The models with effective thresholds between $3m_\text{th}$ and $5m_\text{th}$ are thus compatible with the data, which is the range used in the error budget.
Without extrapolation, the data prefer a threshold at $5m_\text{th}$ or above, which would raise $m_\text{th}\beta$ by about $0.01$, within this uncertainty.

By contrast, densities enhanced near threshold are disfavored.
For $\rho_c=\rho_0\big(1+\eta\, e^{-(M-3m_\text{th})\beta}\big)$ with $\eta=1$, which lowers $m_\text{th}\beta$ by $0.006$--$0.009$, we find $\chi^2=4$--$6$ with the extrapolation in $\beta^{-\omega}$, and $18$--$30$ in $\beta^{-2}$.
Since the covariance is estimated, these values are not calibrated significances, but they disfavor such densities, strongly so with $\beta^{-2}$.
This lattice information supports the continuum model of the main text, but does not enter the estimate itself.

\section*{C. Tests in solvable theories}
We provide partial tests of our method using solvable thermal CFTs.
None of the models considered here has the spectral structure of the Ising zero mode, an isolated particle followed by a three-particle continuum.
The tests below thus serve primarily as checks of the exact ingredients of the method, and isolate the role of the continuum model.

\subsection*{C.1 Two-dimensional Ising model}
We show here that the exact ingredients of the method work in the $2d$ Ising model, while the continuum model of the main text fails.
On $S^1_\beta\times\mathbb{R}$, the spin correlator is known exactly, $g(\tau,x)=\big[\pi^2/(\sin^2\pi\tau+\sinh^2\pi x)\big]^{1/8}$.
Its zero mode is a discrete sum over $\sigma$ and its descendants, of masses $2\pi(\frac{1}{8}+2j)$, so that $m_\text{th}\beta=\pi/4$ and the next state lies at $17m_\text{th}$.
This theory thus has neither particles nor continuum.

The method carries over to one reduced dimension with minor changes.
The kernel $K_0(Mx)$ becomes $e^{-Mx}/(2M)$, the sum rule in Eq.~\eqref{eq:weight} follows from the absence of a term $|x|$ in $G$, and the thermal OPE contains only the identity and its Virasoro descendants.
Since the sum over images diverges for $\Delta_\sigma<\frac{1}{2}$, we use the folded OPE truncated at $\Delta\le4$ or $\Delta\le6$.
The exact ingredients work.
The truncated OPE reproduces the exact $G$ to $5\times10^{-4}$ for $x\le0.4$, and the exact spectrum satisfies the sum rule to $2\times10^{-7}$ with $1000$ states.

The continuum model of the main text, however, fails (Table~\ref{tab:S2d}).
With $\rho_c=\rho_0$ from $3m_\text{th}$, the solution is $m_\text{th}\beta\sim0.60$, $24\%$ below $\pi/4$, although it varies by only $3\%$ over the window.
The reason is the residue.
By Eq.~\eqref{eq:SZ}, $Z\propto(\text{threshold})^{2\gamma}$ with $\gamma=\Delta_\sigma-\frac{d-2}{2}=\frac{1}{8}$, and the model places $T=0$ weight between $3m_\text{th}$ and $17m_\text{th}$, where the exact spectrum has none.
With the threshold at $9.9\,m_\text{th}$, which reproduces the exact residue, the solution is $0.790$, within $0.6\%$ of $\pi/4$.

The situation is different in $3d$.
There, the threshold $3m_\text{th}$ follows from kinematics, and $\gamma=0.018$, so that $Z$ changes by only $2\%$ between $3m_\text{th}$ and $5m_\text{th}$.
This test shows, however, that the result depends on where the continuum starts, and that flatness in $x$ does not detect a wrong choice.
This motivates the uncertainty assigned in Sec.~B.3.

\subsection*{C.2 $\mathrm{O}(N)$ model at large $N$}
We now consider the $\mathrm{O}(N)$ model at large $N$, which tests the normalization of the method and, through a composite operator, the role of the continuum.
At $N=\infty$, the field $\phi$ is free with a thermal mass $m_\text{th}\beta=2\log\big(\frac{1+\sqrt{5}}{2}\big)$~\cite{Sachdev:1993pr}.
Its zero mode is $G=2K_0(m_\text{th} x)$, i.e.\ a single particle with $Z/2\pi=2$ and no continuum.
In the method, $\Delta_\phi=\frac{1}{2}$ and $c_\text{UV}\sim2\gamma\to0$ with $\gamma=\Delta_\phi-\frac{1}{2}$.
All thermal tails vanish, since $c_\mathcal{O}=0$ for integer $\Delta_\mathcal{O}$, and Eq.~\eqref{eq:SZ} gives $Z/2\pi\to2$ for any threshold.
The method is therefore exact at $N=\infty$, which checks the sum rule and its normalization, but this limit is blind to the continuum.
Only the leading sum rule applies here, since $\phi\times\phi$ contains operators at the dimensions $\Delta=2n$, such as the singlet at $\Delta=2$, where terms $x^{2n}\log(x)$ are allowed.

\begin{table}[t]
    \caption{$2d$ Ising: solution $m_\text{th}\beta$, averaged over $x=0.1$, $0.2$, $0.3$, $0.4$, with the exact $G$ on the OPE side, compared with $\pi/4=0.785$.}
    \label{tab:S2d}
    \begin{ruledtabular}
        \begin{tabular}{lcc}
            continuum model & $m_\text{th}\beta$ & deviation\\ \hline
            $\rho_0$ from $3m_\text{th}$, no tails & 0.593 & $-25\%$\\
            $\rho_0$ from $3m_\text{th}$, tails up to $\Delta=2,4,6$, $M_\text{UV}=4$ & 0.610, 0.600, 0.630 & $-20$ to $-24\%$\\
            same, $M_\text{UV}=2\pi$ & 0.601, 0.599, 0.601 & $-24\%$\\
            $\rho_0$ from $2m_\text{th}$, $4m_\text{th}$, tails up to $\Delta=4$, $M_\text{UV}=4$ & 0.56, 0.64 & $-29\%$, $-19\%$\\
            $\rho_0$ from $9.9\,m_\text{th}$ (exact residue), tails up to $\Delta=4$ from $\max(4,9.9\,m_\text{th})$ & 0.790 & $+0.6\%$
        \end{tabular}
    \end{ruledtabular}
\end{table}

\begin{table}[t]
    \caption{$m_\text{th}\beta$ at fixed $\beta$ ($3d$, fit window $1.5\le x_1/\beta\le3$, jackknife errors before the scale factor of Sec.~D.3).}
    \label{tab:Sbeta}
    \begin{ruledtabular}
        \begin{tabular}{lcccccc}
            $\beta$ & 12 & 16 & 20 & 24 & 32 & 40\\ \hline
            $m_\text{th}\beta$ & 0.8415(21) & 0.8419(32) & 0.8392(29) & 0.8384(29) & 0.8361(47) & 0.8378(55)
        \end{tabular}
    \end{ruledtabular}
\end{table}

To test the continuum, we consider instead the composite $\phi^{(i}\phi^j\phi^{k)}$ at $N=\infty$, of dimension $\frac{3}{2}$, whose correlator is the cube of that of $\phi$.
Its zero mode,
\begin{equation}
    G(x)
    =
    8 \sum_{n_1+n_2+n_3=0} K_0(m_{n_1}x)\, K_0(m_{n_2}x)\, K_0(m_{n_3}x)\,,
    \qquad
    m_n=\sqrt{m_\text{th}^2+(2\pi n)^2}\,,
\end{equation}
is an exact sum of two-dimensional three-body phase spaces with threshold $3m_\text{th}$.
In the normalization of the main text $\rho_0=1$, and the exact density is enhanced near threshold, with $\rho/\rho_0=3.9$ at $3m_\text{th}$ and $1.0$ at $7.3\,m_\text{th}$.
This shape is that of free bosons.
In an interacting massive theory in two dimensions, the S-matrix at threshold is generically $S(0)=-1$, and the density near threshold is suppressed instead~\cite{Cardy:1993sx}.
Transplanting these shapes onto the Ising continuum between $3m_\text{th}$ and the onset of the tails shifts $m_\text{th}\beta$ by $-0.036$ for the free shape and by $+0.014$ for its inverse.
The lattice profile of Sec.~B.4 disfavors densities enhanced near threshold.

\begin{figure}[t]
    \centering
    \includegraphics[width=0.48\textwidth]{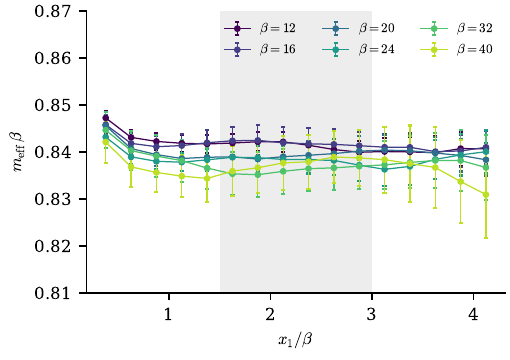}
    \hfill
    \includegraphics[width=0.48\textwidth]{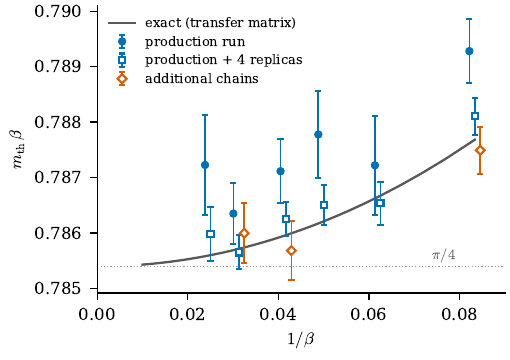}
    \caption{Monte Carlo determination of $m_\text{th}\beta$.
    Left: effective mass of the $3d$ wall--wall correlator, in the periodic form with step $\beta/4$, with the fit window shown as a grey band.
    Right: $2d$ validation, with the Monte Carlo values (production run, production run combined with four replicas, and additional chains) against the exact decay rate of the periodic strip (line), which tends to $\pi/4$.}
    \label{fig:SMC}
\end{figure}

The informative order is $1/N$.
The model continuum carries weight $c_\text{UV}\sim2\gamma_\phi$, and the Ising value $\gamma=0.018$ corresponds to $N\sim7.4$ with $\gamma_\phi=4/(3\pi^2N)$.
A test at this order requires the three-particle continuum and the screening mass of $\phi$ at order $1/N$, which we leave for future work.

\subsection*{C.3 Holographic theories}
Finally, we comment on holographic theories.
At infinite $N$, the screening masses of a single-trace operator are the normal modes of the dual field on the Euclidean black brane, i.e.\ a discrete tower without multi-particle continuum.
As in $2d$, such theories test the exact ingredients of the method, but not the model of the continuum.

\section*{D. Details on Monte Carlo}
In this appendix, we give the details of our Monte Carlo determination of $m_\text{th}\beta$, and validate the procedure in the $2d$ Ising model.

\subsection*{D.1 Simulations}
We first describe the simulations and the estimator.
We simulate the nearest-neighbor Ising model on the simple cubic lattice at $J_c=0.221654626$~\cite{Ferrenberg:2018zst}, on periodic lattices of $\beta\times L\times L$ sites with $\beta\in\{12,16,20,24,32,40\}$ and $L=12\beta$, using single-cluster Wolff updates~\cite{Wolff:1988uh}.
We measure the correlator of wall magnetizations $S(x_1)=\sum_{\tau,x_2}s$ with the improved estimator $W(d)\propto\big\langle|C|^{-1}\sum_{x_1}n_C(x_1)\,n_C(x_1+d)\big\rangle$, where $n_C(x_1)$ is the number of sites of the flipped cluster $C$ in the wall $x_1$.
On the periodic lattice, reflection positivity makes $W$ a positive sum of terms $\cosh[M(x_1-L/2)]$.
Terms with excited states on both sides of the insertions are suppressed by about $e^{-m_\text{th} L}\sim e^{-10}$, so that the effective mass decreases towards $m_\text{th}$.
For $\beta\le20$ we run one chain of 40 bins, and for $\beta\ge24$ two chains of 20 bins, for a total cost of about 1.3 core-hours.
Each chain performs $60\,000$ cluster updates for thermalization and then $70\,000$ to $120\,000$ per bin.

The chains start from random configurations, and at $\beta\ge24$ the first bins are not in equilibrium.
In each chain, we drop all bins up to the last one whose mean cluster size is below $0.9$ times the median of the chain, plus one more bin.
Removing in addition the first quarter of the kept bins changes the continuum value of Sec.~D.3 by only $+0.0007$.
We use jackknife errors with blocks of two consecutive bins within chains.
Single bins give similar errors, whereas blocks of four leave too few blocks and give unreliable errors in the $2d$ test of Sec.~D.4.
The overall scale of the errors is calibrated in Sec.~D.3.

\subsection*{D.2 Effective mass and fits}
We now extract $m_\text{th}\beta$ at each $\beta$.
The effective mass reaches a plateau at $x_1\sim\beta$ and remains flat up to $4\beta$ for every $\beta$ (Fig.~\ref{fig:SMC}).
At each $\beta$, we fit $A\cosh[m_\text{th}(x_1-L/2)]$ to $\log(W)$ for $1.5\le x_1/\beta\le3$ (Table~\ref{tab:Sbeta}).
The windows $[1,2.5]$, $[2,3.5]$ and $[2.5,4]$ change the results at fixed $\beta$ by at most $0.002$, and the extrapolated value of Sec.~D.3 by $-0.0011$ to $+0.0018$.
We take half this range, $0.0015$, as the uncertainty from the fit window.
At $\beta=12$, short runs with $L/\beta=6$, $12$ and $16$ give $0.854(7)$, $0.835(6)$ and $0.841(4)$, so $L/\beta=12$ is sufficient.

\subsection*{D.3 Continuum extrapolation}
We now extrapolate to the continuum, which is the main source of uncertainty of the Monte Carlo value.
The values fall by only about $0.004$ between $\beta=12$ and $40$, comparable to their errors, and the data do not determine the form of the corrections.
The leading correction to scaling is $\beta^{-\omega}$, with $\omega=\Delta_{\epsilon'}-3=0.830$.
We model the subleading corrections by $\beta^{-2}$, from the cubic anisotropy of the lattice ($\Delta_C-3\sim2.02$) and from analytic lattice artifacts.
With both corrections free, the data cannot separate them, and the error grows to about $0.016$ (Table~\ref{tab:Sfits}).

\begin{table}[t]
    \caption{Continuum extrapolations of the values of Table~\ref{tab:Sbeta}. Last line: Gaussian prior on $c$ of width $0.3$ and $0.6$, errors at fixed $\beta$ multiplied by $S=1.66$.}
    \label{tab:Sfits}
    \begin{ruledtabular}
        \begin{tabular}{lcc}
            fit & $\beta\ge12$ & $\beta\ge16$\\ \hline
            $a+b\beta^{-\omega}$ & 0.8343(46) & 0.8312(76)\\
            $a+c\beta^{-2}$ & 0.8375(24) & 0.8355(37)\\
            $a+b\beta^{-\omega}+c\beta^{-2}$ & 0.829(16) & 0.840(26)\\
            $a+b\beta^{-\omega}+c\beta^{-2}$, prior on $c$ & 0.8342(77), 0.8342(81) & --
        \end{tabular}
    \end{ruledtabular}
\end{table}

\begin{table}[t]
    \caption{$2d$ validation: Monte Carlo at fixed $\beta$, with the same estimator as in $3d$, against the exact value.}
    \label{tab:S2dMC}
    \begin{ruledtabular}
        \begin{tabular}{lcccccc}
            $\beta$ & 12 & 16 & 20 & 24 & 32 & 40\\ \hline
            production run & 0.7893(6) & 0.7872(9) & 0.7878(8) & 0.7871(6) & 0.7864(5) & 0.7872(9)\\
            with 4 replicas & 0.7881(3) & 0.7865(4) & 0.7865(4) & 0.7863(3) & 0.7857(3) & 0.7860(5)\\
            exact & 0.78768 & 0.78667 & 0.78621 & 0.78596 & 0.78571 & 0.78560
        \end{tabular}
    \end{ruledtabular}
\end{table}

We first calibrate the jackknife errors.
The two chains at $\beta\ge24$, and the two halves of the single chain at $\beta\le20$, differ by $\chi^2=16.6$ for 6 degrees of freedom.
We therefore multiply the errors at fixed $\beta$ by $S=1.66$.
This is conservative, since the residuals of the fit $a+b\beta^{-\omega}$ give $\chi^2=0.4$ for 4 degrees of freedom, and the $2d$ runs of Sec.~D.4 give $S=1.27$.

We then constrain the coefficient $c$ of $\beta^{-2}$ with a prior.
In the $2d$ Ising model, the same correction is known exactly, $c=\pi^3/96=0.323$ (Sec.~D.4).
Assuming that the $3d$ coefficient has a similar size, we fit $a+b\beta^{-\omega}+c\beta^{-2}$ with a Gaussian prior on $c$ of mean zero and width $0.3$--$0.6$.
This gives $0.8342(77)$ and $0.8342(81)$ for the two widths.
To the larger error we add in quadrature the fit window ($0.0015$) and the correction model ($0.0030$), i.e.\ the largest shift among wider priors, the replacement of $\beta^{-2}$ by $\beta^{-2\omega}$ and the omission of $\beta=12$.
Hence $m_\text{th}\beta=0.834(9)$.
The prior mainly affects the error bar.
Widths $1.2$ and $2.4$ give $0.8340(92)$ and $0.8335(124)$, and the unconstrained fit gives $0.829(26)$ with scaled errors.
Higher statistics, larger $\beta$ or an improved action would remove this dependence.

\subsection*{D.4 Validation in two dimensions}
We finally test the whole procedure in the $2d$ Ising model, where the exact value is known at each $\beta$.
We use $J_c=\frac{1}{2}\log(1+\sqrt{2})$, the same algorithm, values of $\beta$, aspect ratio, statistics and analysis as in $3d$.
On a periodic strip of width $\beta$, the transfer matrix along $x_1$ is known exactly~\cite{Kaufman:1949ks}, and the inverse correlation length is
\begin{equation}
    \frac{1}{\xi}
    =
    \frac{1}{2} \Big[ \sum_{k=0}^{\beta-1} \gamma\Big(\frac{\pi(2k+1)}{\beta}\Big) - \sum_{k=0}^{\beta-1} \gamma\Big(\frac{2\pi k}{\beta}\Big) \Big]\,,
    \qquad
    \cosh\gamma(q)=2-\cos q\,.
\end{equation}
It gives $\beta/\xi=\pi/4+\pi^3/(96\beta^2)+\dots$, which we checked against a direct diagonalization of the transfer matrix.

The original production run lies slightly above the exact values, with a common offset of $+0.0013(3)$.
To test whether this reflects a bias of the procedure, we repeated the production run four times with new seeds, and ran 16 additional chains.
These new chains show no common offset, $+0.0000(2)$, so that the excess of the original run is not reproduced.
Over all 61 chains, $\chi^2=98$, i.e.\ an error scale of $1.27$.

For the full procedure, we pool the chains at each $\beta$ as in $3d$ (Table~\ref{tab:S2dMC} and Fig.~\ref{fig:SMC}).
The procedure used in $3d$, $a+b\beta^{-\omega}+c\beta^{-2}$ with the prior on $c$, gives $0.7847(11)$ and $0.7853(15)$ for the two widths, against $\pi/4=0.78540$.
These checks are sensitive to biases of order $0.001$, several times smaller than the $3d$ errors.
They do not cover the $\beta^{-\omega}$ correction, which has no $2d$ counterpart, nor the contamination by multi-particle states, which lie closer to the particle in $3d$.
The flat $3d$ plateau from $x_1\sim\beta$ addresses the latter.

%% file: apssamp.bbl
\begin{thebibliography}{63}%
\makeatletter
\providecommand \@ifxundefined [1]{%
 \@ifx{#1\undefined}
}%
\providecommand \@ifnum [1]{%
 \ifnum #1\expandafter \@firstoftwo
 \else \expandafter \@secondoftwo
 \fi
}%
\providecommand \@ifx [1]{%
 \ifx #1\expandafter \@firstoftwo
 \else \expandafter \@secondoftwo
 \fi
}%
\providecommand \natexlab [1]{#1}%
\providecommand \enquote  [1]{``#1''}%
\providecommand \bibnamefont  [1]{#1}%
\providecommand \bibfnamefont [1]{#1}%
\providecommand \citenamefont [1]{#1}%
\providecommand \href@noop [0]{\@secondoftwo}%
\providecommand \href [0]{\begingroup \@sanitize@url \@href}%
\providecommand \@href[1]{\@@startlink{#1}\@@href}%
\providecommand \@@href[1]{\endgroup#1\@@endlink}%
\providecommand \@sanitize@url [0]{\catcode `\\12\catcode `\$12\catcode `\&12\catcode `\#12\catcode `\^12\catcode `\_12\catcode `\%12\relax}%
\providecommand \@@startlink[1]{}%
\providecommand \@@endlink[0]{}%
\providecommand \url  [0]{\begingroup\@sanitize@url \@url }%
\providecommand \@url [1]{\endgroup\@href {#1}{\urlprefix }}%
\providecommand \urlprefix  [0]{URL }%
\providecommand \Eprint [0]{\href }%
\providecommand \doibase [0]{https://doi.org/}%
\providecommand \selectlanguage [0]{\@gobble}%
\providecommand \bibinfo  [0]{\@secondoftwo}%
\providecommand \bibfield  [0]{\@secondoftwo}%
\providecommand \translation [1]{[#1]}%
\providecommand \BibitemOpen [0]{}%
\providecommand \bibitemStop [0]{}%
\providecommand \bibitemNoStop [0]{.\EOS\space}%
\providecommand \EOS [0]{\spacefactor3000\relax}%
\providecommand \BibitemShut  [1]{\csname bibitem#1\endcsname}%
\let\auto@bib@innerbib\@empty
\bibitem [{\citenamefont {Sachdev}(2011)}]{Sachdev:2011fcc}%
  \BibitemOpen
  \bibfield  {author} {\bibinfo {author} {\bibfnamefont {S.}~\bibnamefont {Sachdev}},\ }\href {https://doi.org/10.1017/cbo9780511973765} {\emph {\bibinfo {title} {{Quantum Phase Transitions}}}}\ (\bibinfo  {publisher} {Cambridge University Press},\ \bibinfo {year} {2011})\BibitemShut {NoStop}%
\bibitem [{\citenamefont {Scholl}\ \emph {et~al.}(2021)\citenamefont {Scholl} \emph {et~al.}}]{Scholl:2020hzx}%
  \BibitemOpen
  \bibfield  {author} {\bibinfo {author} {\bibfnamefont {P.}~\bibnamefont {Scholl}} \emph {et~al.},\ }\bibfield  {title} {\bibinfo {title} {{Quantum simulation of 2D antiferromagnets with hundreds of Rydberg atoms}},\ }\href {https://doi.org/10.1038/s41586-021-03585-1} {\bibfield  {journal} {\bibinfo  {journal} {Nature}\ }\textbf {\bibinfo {volume} {595}},\ \bibinfo {pages} {233} (\bibinfo {year} {2021})},\ \Eprint {https://arxiv.org/abs/2012.12268} {arXiv:2012.12268 [quant-ph]} \BibitemShut {NoStop}%
\bibitem [{\citenamefont {Ebadi}\ \emph {et~al.}(2021)\citenamefont {Ebadi} \emph {et~al.}}]{Ebadi:2020ldi}%
  \BibitemOpen
  \bibfield  {author} {\bibinfo {author} {\bibfnamefont {S.}~\bibnamefont {Ebadi}} \emph {et~al.},\ }\bibfield  {title} {\bibinfo {title} {{Quantum phases of matter on a 256-atom programmable quantum simulator}},\ }\href {https://doi.org/10.1038/s41586-021-03582-4} {\bibfield  {journal} {\bibinfo  {journal} {Nature}\ }\textbf {\bibinfo {volume} {595}},\ \bibinfo {pages} {227} (\bibinfo {year} {2021})},\ \Eprint {https://arxiv.org/abs/2012.12281} {arXiv:2012.12281 [quant-ph]} \BibitemShut {NoStop}%
\bibitem [{\citenamefont {Sachdev}(1997)}]{Sachdev:1996ed}%
  \BibitemOpen
  \bibfield  {author} {\bibinfo {author} {\bibfnamefont {S.}~\bibnamefont {Sachdev}},\ }\bibfield  {title} {\bibinfo {title} {{Theory of finite temperature crossovers near quantum critical points close to, or above, their upper critical dimension}},\ }\href {https://doi.org/10.1103/PhysRevB.55.142} {\bibfield  {journal} {\bibinfo  {journal} {Phys. Rev. B}\ }\textbf {\bibinfo {volume} {55}},\ \bibinfo {pages} {142} (\bibinfo {year} {1997})},\ \Eprint {https://arxiv.org/abs/cond-mat/9606083} {arXiv:cond-mat/9606083} \BibitemShut {NoStop}%
\bibitem [{\citenamefont {Chubukov}\ \emph {et~al.}(1994)\citenamefont {Chubukov}, \citenamefont {Sachdev},\ and\ \citenamefont {Ye}}]{Chubukov:1993aau}%
  \BibitemOpen
  \bibfield  {author} {\bibinfo {author} {\bibfnamefont {A.~V.}\ \bibnamefont {Chubukov}}, \bibinfo {author} {\bibfnamefont {S.}~\bibnamefont {Sachdev}},\ and\ \bibinfo {author} {\bibfnamefont {J.}~\bibnamefont {Ye}},\ }\bibfield  {title} {\bibinfo {title} {{Theory of two-dimensional quantum Heisenberg antiferromagnets with a nearly critical ground state}},\ }\href {https://doi.org/10.1103/PhysRevB.49.11919} {\bibfield  {journal} {\bibinfo  {journal} {Phys. Rev. B}\ }\textbf {\bibinfo {volume} {49}},\ \bibinfo {pages} {11919} (\bibinfo {year} {1994})},\ \Eprint {https://arxiv.org/abs/cond-mat/9304046} {arXiv:cond-mat/9304046} \BibitemShut {NoStop}%
\bibitem [{\citenamefont {Sachdev}(1993)}]{Sachdev:1993pr}%
  \BibitemOpen
  \bibfield  {author} {\bibinfo {author} {\bibfnamefont {S.}~\bibnamefont {Sachdev}},\ }\bibfield  {title} {\bibinfo {title} {{Polylogarithm identities in a conformal field theory in three-dimensions}},\ }\href {https://doi.org/10.1016/0370-2693(93)90935-B} {\bibfield  {journal} {\bibinfo  {journal} {Phys. Lett. B}\ }\textbf {\bibinfo {volume} {309}},\ \bibinfo {pages} {285} (\bibinfo {year} {1993})},\ \Eprint {https://arxiv.org/abs/hep-th/9305131} {arXiv:hep-th/9305131} \BibitemShut {NoStop}%
\bibitem [{\citenamefont {Matos}(2026{\natexlab{a}})}]{Matos:inprep}%
  \BibitemOpen
  \bibfield  {author} {\bibinfo {author} {\bibfnamefont {J.}~\bibnamefont {Matos}},\ }\href@noop {} {\bibinfo {title} {{Forward scattering from screening masses in the 3D Ising model}}} (\bibinfo {year} {2026}{\natexlab{a}}),\ \bibinfo {note} {to appear}\BibitemShut {NoStop}%
\bibitem [{\citenamefont {Matos}(2026{\natexlab{b}})}]{Matos:2026kgi}%
  \BibitemOpen
  \bibfield  {author} {\bibinfo {author} {\bibfnamefont {J.}~\bibnamefont {Matos}},\ }\href@noop {} {\bibinfo {title} {{Monte Carlo reconstruction of symmetry-twisted partition function ratios: the critical 3D Ising}}} (\bibinfo {year} {2026}{\natexlab{b}}),\ \Eprint {https://arxiv.org/abs/2607.00106} {arXiv:2607.00106 [hep-lat]} \BibitemShut {NoStop}%
\bibitem [{\citenamefont {Wei}\ \emph {et~al.}(2026)\citenamefont {Wei}, \citenamefont {Sandvik}, \citenamefont {Yao},\ and\ \citenamefont {Sachdev}}]{Wei:inprep}%
  \BibitemOpen
  \bibfield  {author} {\bibinfo {author} {\bibfnamefont {J.}~\bibnamefont {Wei}}, \bibinfo {author} {\bibfnamefont {A.~W.}\ \bibnamefont {Sandvik}}, \bibinfo {author} {\bibfnamefont {N.~Y.}\ \bibnamefont {Yao}},\ and\ \bibinfo {author} {\bibfnamefont {S.}~\bibnamefont {Sachdev}},\ }\href@noop {} {\bibinfo {title} {{Thermal quantum criticality of the Ising model in two spatial dimensions}}} (\bibinfo {year} {2026}),\ \bibinfo {note} {to appear}\BibitemShut {NoStop}%
\bibitem [{\citenamefont {El-Showk}\ and\ \citenamefont {Papadodimas}(2012)}]{El-Showk:2011yvt}%
  \BibitemOpen
  \bibfield  {author} {\bibinfo {author} {\bibfnamefont {S.}~\bibnamefont {El-Showk}}\ and\ \bibinfo {author} {\bibfnamefont {K.}~\bibnamefont {Papadodimas}},\ }\bibfield  {title} {\bibinfo {title} {{Emergent Spacetime and Holographic CFTs}},\ }\href {https://doi.org/10.1007/JHEP10(2012)106} {\bibfield  {journal} {\bibinfo  {journal} {JHEP}\ }\textbf {\bibinfo {volume} {10}}\bibfield  {number} {\bibinfo  {number} { (2012)},\ \bibinfo {pages} {106}},\ }\Eprint {https://arxiv.org/abs/1101.4163} {arXiv:1101.4163 [hep-th]} \BibitemShut {NoStop}%
\bibitem [{\citenamefont {Iliesiu}\ \emph {et~al.}(2018)\citenamefont {Iliesiu}, \citenamefont {Kolo{\u{g}}lu}, \citenamefont {Mahajan}, \citenamefont {Perlmutter},\ and\ \citenamefont {Simmons-Duffin}}]{Iliesiu:2018fao}%
  \BibitemOpen
  \bibfield  {author} {\bibinfo {author} {\bibfnamefont {L.}~\bibnamefont {Iliesiu}}, \bibinfo {author} {\bibfnamefont {M.}~\bibnamefont {Kolo{\u{g}}lu}}, \bibinfo {author} {\bibfnamefont {R.}~\bibnamefont {Mahajan}}, \bibinfo {author} {\bibfnamefont {E.}~\bibnamefont {Perlmutter}},\ and\ \bibinfo {author} {\bibfnamefont {D.}~\bibnamefont {Simmons-Duffin}},\ }\bibfield  {title} {\bibinfo {title} {{The Conformal Bootstrap at Finite Temperature}},\ }\href {https://doi.org/10.1007/JHEP10(2018)070} {\bibfield  {journal} {\bibinfo  {journal} {JHEP}\ }\textbf {\bibinfo {volume} {10}}\bibfield  {number} {\bibinfo  {number} { (2018)},\ \bibinfo {pages} {070}},\ }\Eprint {https://arxiv.org/abs/1802.10266} {arXiv:1802.10266 [hep-th]} \BibitemShut {NoStop}%
\bibitem [{\citenamefont {Gobeil}\ \emph {et~al.}(2019)\citenamefont {Gobeil}, \citenamefont {Maloney}, \citenamefont {Ng},\ and\ \citenamefont {Wu}}]{Gobeil:2018fzy}%
  \BibitemOpen
  \bibfield  {author} {\bibinfo {author} {\bibfnamefont {Y.}~\bibnamefont {Gobeil}}, \bibinfo {author} {\bibfnamefont {A.}~\bibnamefont {Maloney}}, \bibinfo {author} {\bibfnamefont {G.~S.}\ \bibnamefont {Ng}},\ and\ \bibinfo {author} {\bibfnamefont {J.-q.}\ \bibnamefont {Wu}},\ }\bibfield  {title} {\bibinfo {title} {{Thermal Conformal Blocks}},\ }\href {https://doi.org/10.21468/SciPostPhys.7.2.015} {\bibfield  {journal} {\bibinfo  {journal} {SciPost Phys.}\ }\textbf {\bibinfo {volume} {7}},\ \bibinfo {pages} {015} (\bibinfo {year} {2019})},\ \Eprint {https://arxiv.org/abs/1802.10537} {arXiv:1802.10537 [hep-th]} \BibitemShut {NoStop}%
\bibitem [{\citenamefont {Petkou}\ and\ \citenamefont {Stergiou}(2018)}]{Petkou:2018ynm}%
  \BibitemOpen
  \bibfield  {author} {\bibinfo {author} {\bibfnamefont {A.~C.}\ \bibnamefont {Petkou}}\ and\ \bibinfo {author} {\bibfnamefont {A.}~\bibnamefont {Stergiou}},\ }\bibfield  {title} {\bibinfo {title} {{Dynamics of Finite-Temperature Conformal Field Theories from Operator Product Expansion Inversion Formulas}},\ }\href {https://doi.org/10.1103/PhysRevLett.121.071602} {\bibfield  {journal} {\bibinfo  {journal} {Phys. Rev. Lett.}\ }\textbf {\bibinfo {volume} {121}},\ \bibinfo {pages} {071602} (\bibinfo {year} {2018})},\ \Eprint {https://arxiv.org/abs/1806.02340} {arXiv:1806.02340 [hep-th]} \BibitemShut {NoStop}%
\bibitem [{\citenamefont {Iliesiu}\ \emph {et~al.}(2019)\citenamefont {Iliesiu}, \citenamefont {Kolo{\u{g}}lu},\ and\ \citenamefont {Simmons-Duffin}}]{Iliesiu:2018zlz}%
  \BibitemOpen
  \bibfield  {author} {\bibinfo {author} {\bibfnamefont {L.}~\bibnamefont {Iliesiu}}, \bibinfo {author} {\bibfnamefont {M.}~\bibnamefont {Kolo{\u{g}}lu}},\ and\ \bibinfo {author} {\bibfnamefont {D.}~\bibnamefont {Simmons-Duffin}},\ }\bibfield  {title} {\bibinfo {title} {{Bootstrapping the 3d Ising model at finite temperature}},\ }\href {https://doi.org/10.1007/JHEP12(2019)072} {\bibfield  {journal} {\bibinfo  {journal} {JHEP}\ }\textbf {\bibinfo {volume} {12}}\bibfield  {number} {\bibinfo  {number} { (2019)},\ \bibinfo {pages} {072}},\ }\Eprint {https://arxiv.org/abs/1811.05451} {arXiv:1811.05451 [hep-th]} \BibitemShut {NoStop}%
\bibitem [{\citenamefont {Manenti}(2020)}]{Manenti:2019wxs}%
  \BibitemOpen
  \bibfield  {author} {\bibinfo {author} {\bibfnamefont {A.}~\bibnamefont {Manenti}},\ }\bibfield  {title} {\bibinfo {title} {{Thermal CFTs in momentum space}},\ }\href {https://doi.org/10.1007/JHEP01(2020)009} {\bibfield  {journal} {\bibinfo  {journal} {JHEP}\ }\textbf {\bibinfo {volume} {01}}\bibfield  {number} {\bibinfo  {number} { (2020)},\ \bibinfo {pages} {009}},\ }\Eprint {https://arxiv.org/abs/1905.01355} {arXiv:1905.01355 [hep-th]} \BibitemShut {NoStop}%
\bibitem [{\citenamefont {Marchetto}\ \emph {et~al.}(2023)\citenamefont {Marchetto}, \citenamefont {Miscioscia},\ and\ \citenamefont {Pomoni}}]{Marchetto:2023fcw}%
  \BibitemOpen
  \bibfield  {author} {\bibinfo {author} {\bibfnamefont {E.}~\bibnamefont {Marchetto}}, \bibinfo {author} {\bibfnamefont {A.}~\bibnamefont {Miscioscia}},\ and\ \bibinfo {author} {\bibfnamefont {E.}~\bibnamefont {Pomoni}},\ }\bibfield  {title} {\bibinfo {title} {{Broken (super) conformal Ward identities at finite temperature}},\ }\href {https://doi.org/10.1007/JHEP12(2023)186} {\bibfield  {journal} {\bibinfo  {journal} {JHEP}\ }\textbf {\bibinfo {volume} {12}}\bibfield  {number} {\bibinfo  {number} { (2023)},\ \bibinfo {pages} {186}},\ }\Eprint {https://arxiv.org/abs/2306.12417} {arXiv:2306.12417 [hep-th]} \BibitemShut {NoStop}%
\bibitem [{\citenamefont {Marchetto}\ \emph {et~al.}(2024)\citenamefont {Marchetto}, \citenamefont {Miscioscia},\ and\ \citenamefont {Pomoni}}]{Marchetto:2023xap}%
  \BibitemOpen
  \bibfield  {author} {\bibinfo {author} {\bibfnamefont {E.}~\bibnamefont {Marchetto}}, \bibinfo {author} {\bibfnamefont {A.}~\bibnamefont {Miscioscia}},\ and\ \bibinfo {author} {\bibfnamefont {E.}~\bibnamefont {Pomoni}},\ }\bibfield  {title} {\bibinfo {title} {{Sum rules {\&} Tauberian theorems at finite temperature}},\ }\href {https://doi.org/10.1007/JHEP09(2024)044} {\bibfield  {journal} {\bibinfo  {journal} {JHEP}\ }\textbf {\bibinfo {volume} {09}}\bibfield  {number} {\bibinfo  {number} { (2024)},\ \bibinfo {pages} {044}},\ }\Eprint {https://arxiv.org/abs/2312.13030} {arXiv:2312.13030 [hep-th]} \BibitemShut {NoStop}%
\bibitem [{\citenamefont {Buric}\ \emph {et~al.}(2024)\citenamefont {Buric}, \citenamefont {Russo}, \citenamefont {Schomerus},\ and\ \citenamefont {Vichi}}]{Buric:2024kxo}%
  \BibitemOpen
  \bibfield  {author} {\bibinfo {author} {\bibfnamefont {I.}~\bibnamefont {Buric}}, \bibinfo {author} {\bibfnamefont {F.}~\bibnamefont {Russo}}, \bibinfo {author} {\bibfnamefont {V.}~\bibnamefont {Schomerus}},\ and\ \bibinfo {author} {\bibfnamefont {A.}~\bibnamefont {Vichi}},\ }\bibfield  {title} {\bibinfo {title} {{Thermal one-point functions and their partial wave decomposition}},\ }\href {https://doi.org/10.1007/JHEP12(2024)021} {\bibfield  {journal} {\bibinfo  {journal} {JHEP}\ }\textbf {\bibinfo {volume} {12}}\bibfield  {number} {\bibinfo  {number} { (2024)},\ \bibinfo {pages} {021}},\ }\Eprint {https://arxiv.org/abs/2408.02747} {arXiv:2408.02747 [hep-th]} \BibitemShut {NoStop}%
\bibitem [{\citenamefont {Barrat}\ \emph {et~al.}(2025{\natexlab{a}})\citenamefont {Barrat}, \citenamefont {Marchetto}, \citenamefont {Miscioscia},\ and\ \citenamefont {Pomoni}}]{Barrat:2025wbi}%
  \BibitemOpen
  \bibfield  {author} {\bibinfo {author} {\bibfnamefont {J.}~\bibnamefont {Barrat}}, \bibinfo {author} {\bibfnamefont {E.}~\bibnamefont {Marchetto}}, \bibinfo {author} {\bibfnamefont {A.}~\bibnamefont {Miscioscia}},\ and\ \bibinfo {author} {\bibfnamefont {E.}~\bibnamefont {Pomoni}},\ }\bibfield  {title} {\bibinfo {title} {{Thermal Bootstrap for the Critical O(N) Model}},\ }\href {https://doi.org/10.1103/PhysRevLett.134.211604} {\bibfield  {journal} {\bibinfo  {journal} {Phys. Rev. Lett.}\ }\textbf {\bibinfo {volume} {134}},\ \bibinfo {pages} {211604} (\bibinfo {year} {2025}{\natexlab{a}})},\ \Eprint {https://arxiv.org/abs/2411.00978} {arXiv:2411.00978 [hep-th]} \BibitemShut {NoStop}%
\bibitem [{\citenamefont {Barrat}\ \emph {et~al.}(2026{\natexlab{a}})\citenamefont {Barrat}, \citenamefont {Bozkurt}, \citenamefont {Marchetto}, \citenamefont {Miscioscia},\ and\ \citenamefont {Pomoni}}]{Barrat:2025nvu}%
  \BibitemOpen
  \bibfield  {author} {\bibinfo {author} {\bibfnamefont {J.}~\bibnamefont {Barrat}}, \bibinfo {author} {\bibfnamefont {D.~N.}\ \bibnamefont {Bozkurt}}, \bibinfo {author} {\bibfnamefont {E.}~\bibnamefont {Marchetto}}, \bibinfo {author} {\bibfnamefont {A.}~\bibnamefont {Miscioscia}},\ and\ \bibinfo {author} {\bibfnamefont {E.}~\bibnamefont {Pomoni}},\ }\bibfield  {title} {\bibinfo {title} {{The analytic bootstrap at finite temperature}},\ }\href {https://doi.org/10.1007/JHEP05(2026)104} {\bibfield  {journal} {\bibinfo  {journal} {JHEP}\ }\textbf {\bibinfo {volume} {05}}\bibfield  {number} {\bibinfo  {number} { (2026)},\ \bibinfo {pages} {104}},\ }\Eprint {https://arxiv.org/abs/2506.06422} {arXiv:2506.06422 [hep-th]} \BibitemShut {NoStop}%
\bibitem [{\citenamefont {Buri{\'c}}\ \emph {et~al.}(2026)\citenamefont {Buri{\'c}}, \citenamefont {Gusev},\ and\ \citenamefont {Parnachev}}]{Buric:2025fye}%
  \BibitemOpen
  \bibfield  {author} {\bibinfo {author} {\bibfnamefont {I.}~\bibnamefont {Buri{\'c}}}, \bibinfo {author} {\bibfnamefont {I.}~\bibnamefont {Gusev}},\ and\ \bibinfo {author} {\bibfnamefont {A.}~\bibnamefont {Parnachev}},\ }\bibfield  {title} {\bibinfo {title} {{Holographic correlators from thermal bootstrap}},\ }\href {https://doi.org/10.1007/JHEP05(2026)059} {\bibfield  {journal} {\bibinfo  {journal} {JHEP}\ }\textbf {\bibinfo {volume} {05}}\bibfield  {number} {\bibinfo  {number} { (2026)},\ \bibinfo {pages} {059}},\ }\Eprint {https://arxiv.org/abs/2508.08373} {arXiv:2508.08373 [hep-th]} \BibitemShut {NoStop}%
\bibitem [{\citenamefont {Niarchos}\ \emph {et~al.}(2025)\citenamefont {Niarchos}, \citenamefont {Papageorgakis}, \citenamefont {Stratoudakis},\ and\ \citenamefont {Woolley}}]{Niarchos:2025cdg}%
  \BibitemOpen
  \bibfield  {author} {\bibinfo {author} {\bibfnamefont {V.}~\bibnamefont {Niarchos}}, \bibinfo {author} {\bibfnamefont {C.}~\bibnamefont {Papageorgakis}}, \bibinfo {author} {\bibfnamefont {A.}~\bibnamefont {Stratoudakis}},\ and\ \bibinfo {author} {\bibfnamefont {M.}~\bibnamefont {Woolley}},\ }\bibfield  {title} {\bibinfo {title} {{Deep finite temperature bootstrap}},\ }\href {https://doi.org/10.1103/qrjx-w4md} {\bibfield  {journal} {\bibinfo  {journal} {Phys. Rev. D}\ }\textbf {\bibinfo {volume} {112}},\ \bibinfo {pages} {126012} (\bibinfo {year} {2025})},\ \Eprint {https://arxiv.org/abs/2508.08560} {arXiv:2508.08560 [hep-th]} \BibitemShut {NoStop}%
\bibitem [{\citenamefont {Barrat}\ \emph {et~al.}(2026{\natexlab{b}})\citenamefont {Barrat}, \citenamefont {Bozkurt}, \citenamefont {Marchetto}, \citenamefont {Miscioscia},\ and\ \citenamefont {Pomoni}}]{Barrat:2025twb}%
  \BibitemOpen
  \bibfield  {author} {\bibinfo {author} {\bibfnamefont {J.}~\bibnamefont {Barrat}}, \bibinfo {author} {\bibfnamefont {D.~N.}\ \bibnamefont {Bozkurt}}, \bibinfo {author} {\bibfnamefont {E.}~\bibnamefont {Marchetto}}, \bibinfo {author} {\bibfnamefont {A.}~\bibnamefont {Miscioscia}},\ and\ \bibinfo {author} {\bibfnamefont {E.}~\bibnamefont {Pomoni}},\ }\bibfield  {title} {\bibinfo {title} {{Analytic thermal bootstrap meets holography}},\ }\href {https://doi.org/10.1007/JHEP05(2026)180} {\bibfield  {journal} {\bibinfo  {journal} {JHEP}\ }\textbf {\bibinfo {volume} {05}}\bibfield  {number} {\bibinfo  {number} { (2026)},\ \bibinfo {pages} {180}},\ }\Eprint {https://arxiv.org/abs/2510.20894} {arXiv:2510.20894 [hep-th]} \BibitemShut {NoStop}%
\bibitem [{\citenamefont {Barrat}\ \emph {et~al.}(2026{\natexlab{c}})\citenamefont {Barrat}, \citenamefont {Bozkurt}, \citenamefont {Marchetto}, \citenamefont {Miscioscia},\ and\ \citenamefont {Pomoni}}]{Barrat:2026jfg}%
  \BibitemOpen
  \bibfield  {author} {\bibinfo {author} {\bibfnamefont {J.}~\bibnamefont {Barrat}}, \bibinfo {author} {\bibfnamefont {D.~N.}\ \bibnamefont {Bozkurt}}, \bibinfo {author} {\bibfnamefont {E.}~\bibnamefont {Marchetto}}, \bibinfo {author} {\bibfnamefont {A.}~\bibnamefont {Miscioscia}},\ and\ \bibinfo {author} {\bibfnamefont {E.}~\bibnamefont {Pomoni}},\ }\href@noop {} {\bibinfo {title} {{Analytic thermal bootstrap in momentum space: From thermal OPE to QNMs}}} (\bibinfo {year} {2026}{\natexlab{c}}),\ \Eprint {https://arxiv.org/abs/2607.24919} {arXiv:2607.24919 [hep-th]} \BibitemShut {NoStop}%
\bibitem [{\citenamefont {Guo}\ \emph {et~al.}(2026)\citenamefont {Guo}, \citenamefont {Li},\ and\ \citenamefont {Shen}}]{Guo:2026xyl}%
  \BibitemOpen
  \bibfield  {author} {\bibinfo {author} {\bibfnamefont {Y.}~\bibnamefont {Guo}}, \bibinfo {author} {\bibfnamefont {Z.}~\bibnamefont {Li}},\ and\ \bibinfo {author} {\bibfnamefont {T.}~\bibnamefont {Shen}},\ }\href@noop {} {\bibinfo {title} {{Thermal Polyakov bootstrap}}} (\bibinfo {year} {2026}),\ \Eprint {https://arxiv.org/abs/2609.28627} {arXiv:2609.28627 [hep-th]} \BibitemShut {NoStop}%
\bibitem [{\citenamefont {Fardelli}\ \emph {et~al.}(2026)\citenamefont {Fardelli}, \citenamefont {Fitzpatrick},\ and\ \citenamefont {Katz}}]{Fardelli:2026zas}%
  \BibitemOpen
  \bibfield  {author} {\bibinfo {author} {\bibfnamefont {G.}~\bibnamefont {Fardelli}}, \bibinfo {author} {\bibfnamefont {A.~L.}\ \bibnamefont {Fitzpatrick}},\ and\ \bibinfo {author} {\bibfnamefont {E.}~\bibnamefont {Katz}},\ }\href@noop {} {\bibinfo {title} {{Improving 3d Ising OPE Coefficients with Fuzzy Sphere Conformal Generators}}} (\bibinfo {year} {2026}),\ \Eprint {https://arxiv.org/abs/2602.04958} {arXiv:2602.04958 [hep-th]} \BibitemShut {NoStop}%
\bibitem [{\citenamefont {Fitzpatrick}\ and\ \citenamefont {Ring}(2026)}]{Fitzpatrick:2026ldc}%
  \BibitemOpen
  \bibfield  {author} {\bibinfo {author} {\bibfnamefont {A.~L.}\ \bibnamefont {Fitzpatrick}}\ and\ \bibinfo {author} {\bibfnamefont {N.}~\bibnamefont {Ring}},\ }\href@noop {} {\bibinfo {title} {{From CFT Data to Thermal Observables and Back Again in 3d Ising}}} (\bibinfo {year} {2026}),\ \Eprint {https://arxiv.org/abs/2611.35090} {arXiv:2611.35090 [hep-th]} \BibitemShut {NoStop}%
\bibitem [{\citenamefont {Kos}\ \emph {et~al.}(2016)\citenamefont {Kos}, \citenamefont {Poland}, \citenamefont {Simmons-Duffin},\ and\ \citenamefont {Vichi}}]{Kos:2016ysd}%
  \BibitemOpen
  \bibfield  {author} {\bibinfo {author} {\bibfnamefont {F.}~\bibnamefont {Kos}}, \bibinfo {author} {\bibfnamefont {D.}~\bibnamefont {Poland}}, \bibinfo {author} {\bibfnamefont {D.}~\bibnamefont {Simmons-Duffin}},\ and\ \bibinfo {author} {\bibfnamefont {A.}~\bibnamefont {Vichi}},\ }\bibfield  {title} {\bibinfo {title} {{Precision Islands in the Ising and $O(N)$ Models}},\ }\href {https://doi.org/10.1007/JHEP08(2016)036} {\bibfield  {journal} {\bibinfo  {journal} {JHEP}\ }\textbf {\bibinfo {volume} {08}}\bibfield  {number} {\bibinfo  {number} { (2016)},\ \bibinfo {pages} {036}},\ }\Eprint {https://arxiv.org/abs/1603.04436} {arXiv:1603.04436 [hep-th]} \BibitemShut {NoStop}%
\bibitem [{\citenamefont {Kubo}(1957)}]{Kubo:1957mj}%
  \BibitemOpen
  \bibfield  {author} {\bibinfo {author} {\bibfnamefont {R.}~\bibnamefont {Kubo}},\ }\bibfield  {title} {\bibinfo {title} {{Statistical mechanical theory of irreversible processes. 1. General theory and simple applications in magnetic and conduction problems}},\ }\href {https://doi.org/10.1143/JPSJ.12.570} {\bibfield  {journal} {\bibinfo  {journal} {J. Phys. Soc. Jap.}\ }\textbf {\bibinfo {volume} {12}},\ \bibinfo {pages} {570} (\bibinfo {year} {1957})}\BibitemShut {NoStop}%
\bibitem [{\citenamefont {Martin}\ and\ \citenamefont {Schwinger}(1959)}]{Martin:1959jp}%
  \BibitemOpen
  \bibfield  {author} {\bibinfo {author} {\bibfnamefont {P.~C.}\ \bibnamefont {Martin}}\ and\ \bibinfo {author} {\bibfnamefont {J.~S.}\ \bibnamefont {Schwinger}},\ }\bibfield  {title} {\bibinfo {title} {{Theory of many particle systems. 1.}},\ }\href {https://doi.org/10.1103/PhysRev.115.1342} {\bibfield  {journal} {\bibinfo  {journal} {Phys. Rev.}\ }\textbf {\bibinfo {volume} {115}},\ \bibinfo {pages} {1342} (\bibinfo {year} {1959})}\BibitemShut {NoStop}%
\bibitem [{\citenamefont {Caron-Huot}(2017)}]{Caron-Huot:2017vep}%
  \BibitemOpen
  \bibfield  {author} {\bibinfo {author} {\bibfnamefont {S.}~\bibnamefont {Caron-Huot}},\ }\bibfield  {title} {\bibinfo {title} {{Analyticity in Spin in Conformal Theories}},\ }\href {https://doi.org/10.1007/JHEP09(2017)078} {\bibfield  {journal} {\bibinfo  {journal} {JHEP}\ }\textbf {\bibinfo {volume} {09}}\bibfield  {number} {\bibinfo  {number} { (2017)},\ \bibinfo {pages} {078}},\ }\Eprint {https://arxiv.org/abs/1703.00278} {arXiv:1703.00278 [hep-th]} \BibitemShut {NoStop}%
\bibitem [{\citenamefont {Reehorst}(2022)}]{Reehorst:2021hmp}%
  \BibitemOpen
  \bibfield  {author} {\bibinfo {author} {\bibfnamefont {M.}~\bibnamefont {Reehorst}},\ }\bibfield  {title} {\bibinfo {title} {{Rigorous bounds on irrelevant operators in the 3d Ising model CFT}},\ }\href {https://doi.org/10.1007/JHEP09(2022)177} {\bibfield  {journal} {\bibinfo  {journal} {JHEP}\ }\textbf {\bibinfo {volume} {09}}\bibfield  {number} {\bibinfo  {number} { (2022)},\ \bibinfo {pages} {177}},\ }\Eprint {https://arxiv.org/abs/2111.12093} {arXiv:2111.12093 [hep-th]} \BibitemShut {NoStop}%
\bibitem [{\citenamefont {Simmons-Duffin}(2017)}]{Simmons-Duffin:2016wlq}%
  \BibitemOpen
  \bibfield  {author} {\bibinfo {author} {\bibfnamefont {D.}~\bibnamefont {Simmons-Duffin}},\ }\bibfield  {title} {\bibinfo {title} {{The Lightcone Bootstrap and the Spectrum of the 3d Ising CFT}},\ }\href {https://doi.org/10.1007/JHEP03(2017)086} {\bibfield  {journal} {\bibinfo  {journal} {JHEP}\ }\textbf {\bibinfo {volume} {03}}\bibfield  {number} {\bibinfo  {number} { (2017)},\ \bibinfo {pages} {086}},\ }\Eprint {https://arxiv.org/abs/1612.08471} {arXiv:1612.08471 [hep-th]} \BibitemShut {NoStop}%
\bibitem [{\citenamefont {K{\"a}ll{\'e}n}(1952)}]{Kallen:1952zz}%
  \BibitemOpen
  \bibfield  {author} {\bibinfo {author} {\bibfnamefont {G.}~\bibnamefont {K{\"a}ll{\'e}n}},\ }\bibfield  {title} {\bibinfo {title} {{On the definition of the Renormalization Constants in Quantum Electrodynamics}},\ }\href {https://doi.org/10.1007/978-3-319-00627-7_90} {\bibfield  {journal} {\bibinfo  {journal} {Helv. Phys. Acta}\ }\textbf {\bibinfo {volume} {25}},\ \bibinfo {pages} {417} (\bibinfo {year} {1952})}\BibitemShut {NoStop}%
\bibitem [{\citenamefont {Lehmann}(1954)}]{Lehmann:1954xi}%
  \BibitemOpen
  \bibfield  {author} {\bibinfo {author} {\bibfnamefont {H.}~\bibnamefont {Lehmann}},\ }\bibfield  {title} {\bibinfo {title} {{On the Properties of propagation functions and renormalization constants of quantized fields}},\ }\href {https://doi.org/10.1007/BF02783624} {\bibfield  {journal} {\bibinfo  {journal} {Nuovo Cim.}\ }\textbf {\bibinfo {volume} {11}},\ \bibinfo {pages} {342} (\bibinfo {year} {1954})}\BibitemShut {NoStop}%
\bibitem [{\citenamefont {Chai}\ \emph {et~al.}(2020)\citenamefont {Chai}, \citenamefont {Chaudhuri}, \citenamefont {Choi}, \citenamefont {Komargodski}, \citenamefont {Rabinovici},\ and\ \citenamefont {Smolkin}}]{Chai:2020zgq}%
  \BibitemOpen
  \bibfield  {author} {\bibinfo {author} {\bibfnamefont {N.}~\bibnamefont {Chai}}, \bibinfo {author} {\bibfnamefont {S.}~\bibnamefont {Chaudhuri}}, \bibinfo {author} {\bibfnamefont {C.}~\bibnamefont {Choi}}, \bibinfo {author} {\bibfnamefont {Z.}~\bibnamefont {Komargodski}}, \bibinfo {author} {\bibfnamefont {E.}~\bibnamefont {Rabinovici}},\ and\ \bibinfo {author} {\bibfnamefont {M.}~\bibnamefont {Smolkin}},\ }\bibfield  {title} {\bibinfo {title} {{Thermal Order in Conformal Theories}},\ }\href {https://doi.org/10.1103/PhysRevD.102.065014} {\bibfield  {journal} {\bibinfo  {journal} {Phys. Rev. D}\ }\textbf {\bibinfo {volume} {102}},\ \bibinfo {pages} {065014} (\bibinfo {year} {2020})},\ \Eprint {https://arxiv.org/abs/2005.03676} {arXiv:2005.03676 [hep-th]} \BibitemShut {NoStop}%
\bibitem [{\citenamefont {Komargodski}\ and\ \citenamefont {Popov}(2025)}]{Komargodski:2024zmt}%
  \BibitemOpen
  \bibfield  {author} {\bibinfo {author} {\bibfnamefont {Z.}~\bibnamefont {Komargodski}}\ and\ \bibinfo {author} {\bibfnamefont {F.~K.}\ \bibnamefont {Popov}},\ }\bibfield  {title} {\bibinfo {title} {{Temperature-Resistant Order in 2+1 Dimensions}},\ }\href {https://doi.org/10.1103/yb7d-6tvc} {\bibfield  {journal} {\bibinfo  {journal} {Phys. Rev. Lett.}\ }\textbf {\bibinfo {volume} {135}},\ \bibinfo {pages} {091602} (\bibinfo {year} {2025})},\ \Eprint {https://arxiv.org/abs/2412.09459} {arXiv:2412.09459 [hep-th]} \BibitemShut {NoStop}%
\bibitem [{SM()}]{SM}%
  \BibitemOpen
  \href@noop {} {}\bibinfo {note} {See Supplemental Material at [URL] for the derivations, the error budget, the corrections to the GFF towers, the lattice test of the continuum, the tests in solvable theories and the details of the Monte Carlo simulations.}\BibitemShut {Stop}%
\bibitem [{Note1()}]{Note1}%
  \BibitemOpen
  \bibinfo {note} {See Refs.~\cite {Caron-Huot:2009ypo,Jia:2026ryl,Grassi:2026ekz} for further discussion on the OPE in momentum space and how it relates to oscillating or exponentially small pieces, and Ref.~\cite {Afkhami-Jeddi:2025wra} for their relation to the black-hole singularity in holography.}\BibitemShut {Stop}%
\bibitem [{Note2()}]{Note2}%
  \BibitemOpen
  \bibinfo {note} {This is closely related to the sum rules discussed in~\cite {Arnaudo:2026axe,Barrat:2026jfg}.}\BibitemShut {Stop}%
\bibitem [{\citenamefont {Ferrenberg}\ \emph {et~al.}(2018)\citenamefont {Ferrenberg}, \citenamefont {Xu},\ and\ \citenamefont {Landau}}]{Ferrenberg:2018zst}%
  \BibitemOpen
  \bibfield  {author} {\bibinfo {author} {\bibfnamefont {A.~M.}\ \bibnamefont {Ferrenberg}}, \bibinfo {author} {\bibfnamefont {J.}~\bibnamefont {Xu}},\ and\ \bibinfo {author} {\bibfnamefont {D.~P.}\ \bibnamefont {Landau}},\ }\bibfield  {title} {\bibinfo {title} {{Pushing the limits of Monte Carlo simulations for the three-dimensional Ising model}},\ }\href {https://doi.org/10.1103/PhysRevE.97.043301} {\bibfield  {journal} {\bibinfo  {journal} {Phys. Rev. E}\ }\textbf {\bibinfo {volume} {97}},\ \bibinfo {pages} {043301} (\bibinfo {year} {2018})},\ \Eprint {https://arxiv.org/abs/1806.03558} {arXiv:1806.03558 [physics.comp-ph]} \BibitemShut {NoStop}%
\bibitem [{\citenamefont {Wolff}(1989)}]{Wolff:1988uh}%
  \BibitemOpen
  \bibfield  {author} {\bibinfo {author} {\bibfnamefont {U.}~\bibnamefont {Wolff}},\ }\bibfield  {title} {\bibinfo {title} {{Collective Monte Carlo Updating for Spin Systems}},\ }\href {https://doi.org/10.1103/PhysRevLett.62.361} {\bibfield  {journal} {\bibinfo  {journal} {Phys. Rev. Lett.}\ }\textbf {\bibinfo {volume} {62}},\ \bibinfo {pages} {361} (\bibinfo {year} {1989})}\BibitemShut {NoStop}%
\bibitem [{\citenamefont {Shifman}\ \emph {et~al.}(1979{\natexlab{a}})\citenamefont {Shifman}, \citenamefont {Vainshtein},\ and\ \citenamefont {Zakharov}}]{Shifman:1978bx}%
  \BibitemOpen
  \bibfield  {author} {\bibinfo {author} {\bibfnamefont {M.~A.}\ \bibnamefont {Shifman}}, \bibinfo {author} {\bibfnamefont {A.~I.}\ \bibnamefont {Vainshtein}},\ and\ \bibinfo {author} {\bibfnamefont {V.~I.}\ \bibnamefont {Zakharov}},\ }\bibfield  {title} {\bibinfo {title} {{QCD and Resonance Physics. Theoretical Foundations}},\ }\href {https://doi.org/10.1016/0550-3213(79)90022-1} {\bibfield  {journal} {\bibinfo  {journal} {Nucl. Phys. B}\ }\textbf {\bibinfo {volume} {147}},\ \bibinfo {pages} {385} (\bibinfo {year} {1979}{\natexlab{a}})}\BibitemShut {NoStop}%
\bibitem [{\citenamefont {Shifman}\ \emph {et~al.}(1979{\natexlab{b}})\citenamefont {Shifman}, \citenamefont {Vainshtein},\ and\ \citenamefont {Zakharov}}]{Shifman:1978by}%
  \BibitemOpen
  \bibfield  {author} {\bibinfo {author} {\bibfnamefont {M.~A.}\ \bibnamefont {Shifman}}, \bibinfo {author} {\bibfnamefont {A.~I.}\ \bibnamefont {Vainshtein}},\ and\ \bibinfo {author} {\bibfnamefont {V.~I.}\ \bibnamefont {Zakharov}},\ }\bibfield  {title} {\bibinfo {title} {{QCD and Resonance Physics: Applications}},\ }\href {https://doi.org/10.1016/0550-3213(79)90023-3} {\bibfield  {journal} {\bibinfo  {journal} {Nucl. Phys. B}\ }\textbf {\bibinfo {volume} {147}},\ \bibinfo {pages} {448} (\bibinfo {year} {1979}{\natexlab{b}})}\BibitemShut {NoStop}%
\bibitem [{\citenamefont {Witczak-Krempa}(2015)}]{Witczak-Krempa:2015pia}%
  \BibitemOpen
  \bibfield  {author} {\bibinfo {author} {\bibfnamefont {W.}~\bibnamefont {Witczak-Krempa}},\ }\bibfield  {title} {\bibinfo {title} {{Constraining Quantum Critical Dynamics: (2+1)D Ising Model and Beyond}},\ }\href {https://doi.org/10.1103/PhysRevLett.114.177201} {\bibfield  {journal} {\bibinfo  {journal} {Phys. Rev. Lett.}\ }\textbf {\bibinfo {volume} {114}},\ \bibinfo {pages} {177201} (\bibinfo {year} {2015})},\ \Eprint {https://arxiv.org/abs/1501.03495} {arXiv:1501.03495 [cond-mat.str-el]} \BibitemShut {NoStop}%
\bibitem [{\citenamefont {Arnaudo}\ \emph {et~al.}(2026)\citenamefont {Arnaudo}, \citenamefont {Iossa}, \citenamefont {Karlsson},\ and\ \citenamefont {Withers}}]{Arnaudo:2026axe}%
  \BibitemOpen
  \bibfield  {author} {\bibinfo {author} {\bibfnamefont {P.}~\bibnamefont {Arnaudo}}, \bibinfo {author} {\bibfnamefont {C.}~\bibnamefont {Iossa}}, \bibinfo {author} {\bibfnamefont {R.}~\bibnamefont {Karlsson}},\ and\ \bibinfo {author} {\bibfnamefont {B.}~\bibnamefont {Withers}},\ }\href@noop {} {\bibinfo {title} {{OPE = QNM}}} (\bibinfo {year} {2026}),\ \Eprint {https://arxiv.org/abs/2607.24909} {arXiv:2607.24909 [hep-th]} \BibitemShut {NoStop}%
\bibitem [{\citenamefont {Hasenbusch}(2010)}]{Hasenbusch:2010hkh}%
  \BibitemOpen
  \bibfield  {author} {\bibinfo {author} {\bibfnamefont {M.}~\bibnamefont {Hasenbusch}},\ }\bibfield  {title} {\bibinfo {title} {{Finite size scaling study of lattice models in the three-dimensional Ising universality class}},\ }\href {https://doi.org/10.1103/PhysRevB.82.174433} {\bibfield  {journal} {\bibinfo  {journal} {Phys. Rev. B}\ }\textbf {\bibinfo {volume} {82}},\ \bibinfo {pages} {174433} (\bibinfo {year} {2010})},\ \Eprint {https://arxiv.org/abs/1004.4486} {arXiv:1004.4486 [cond-mat.stat-mech]} \BibitemShut {NoStop}%
\bibitem [{\citenamefont {Fitzpatrick}\ and\ \citenamefont {Huang}(2019)}]{Fitzpatrick:2019zqz}%
  \BibitemOpen
  \bibfield  {author} {\bibinfo {author} {\bibfnamefont {A.~L.}\ \bibnamefont {Fitzpatrick}}\ and\ \bibinfo {author} {\bibfnamefont {K.-W.}\ \bibnamefont {Huang}},\ }\bibfield  {title} {\bibinfo {title} {{Universal Lowest-Twist in CFTs from Holography}},\ }\href {https://doi.org/10.1007/JHEP08(2019)138} {\bibfield  {journal} {\bibinfo  {journal} {JHEP}\ }\textbf {\bibinfo {volume} {08}}\bibfield  {number} {\bibinfo  {number} { (2019)},\ \bibinfo {pages} {138}},\ }\Eprint {https://arxiv.org/abs/1903.05306} {arXiv:1903.05306 [hep-th]} \BibitemShut {NoStop}%
\bibitem [{\citenamefont {Alday}\ \emph {et~al.}(2021)\citenamefont {Alday}, \citenamefont {Kolo{\u{g}}lu},\ and\ \citenamefont {Zhiboedov}}]{Alday:2020eua}%
  \BibitemOpen
  \bibfield  {author} {\bibinfo {author} {\bibfnamefont {L.~F.}\ \bibnamefont {Alday}}, \bibinfo {author} {\bibfnamefont {M.}~\bibnamefont {Kolo{\u{g}}lu}},\ and\ \bibinfo {author} {\bibfnamefont {A.}~\bibnamefont {Zhiboedov}},\ }\bibfield  {title} {\bibinfo {title} {{Holographic correlators at finite temperature}},\ }\href {https://doi.org/10.1007/JHEP06(2021)082} {\bibfield  {journal} {\bibinfo  {journal} {JHEP}\ }\textbf {\bibinfo {volume} {06}}\bibfield  {number} {\bibinfo  {number} { (2021)},\ \bibinfo {pages} {082}},\ }\Eprint {https://arxiv.org/abs/2009.10062} {arXiv:2009.10062 [hep-th]} \BibitemShut {NoStop}%
\bibitem [{\citenamefont {Barrat}\ \emph {et~al.}(2025{\natexlab{b}})\citenamefont {Barrat}, \citenamefont {Fiol}, \citenamefont {Marchetto}, \citenamefont {Miscioscia},\ and\ \citenamefont {Pomoni}}]{Barrat:2024aoa}%
  \BibitemOpen
  \bibfield  {author} {\bibinfo {author} {\bibfnamefont {J.}~\bibnamefont {Barrat}}, \bibinfo {author} {\bibfnamefont {B.}~\bibnamefont {Fiol}}, \bibinfo {author} {\bibfnamefont {E.}~\bibnamefont {Marchetto}}, \bibinfo {author} {\bibfnamefont {A.}~\bibnamefont {Miscioscia}},\ and\ \bibinfo {author} {\bibfnamefont {E.}~\bibnamefont {Pomoni}},\ }\bibfield  {title} {\bibinfo {title} {{Conformal line defects at finite temperature}},\ }\href {https://doi.org/10.21468/SciPostPhys.18.1.018} {\bibfield  {journal} {\bibinfo  {journal} {SciPost Phys.}\ }\textbf {\bibinfo {volume} {18}},\ \bibinfo {pages} {018} (\bibinfo {year} {2025}{\natexlab{b}})},\ \Eprint {https://arxiv.org/abs/2407.14600} {arXiv:2407.14600 [hep-th]} \BibitemShut {NoStop}%
\bibitem [{\citenamefont {Li}\ \emph {et~al.}(2026)\citenamefont {Li}, \citenamefont {Nakayama},\ and\ \citenamefont {Nishioka}}]{Li:2026udh}%
  \BibitemOpen
  \bibfield  {author} {\bibinfo {author} {\bibfnamefont {Y.}~\bibnamefont {Li}}, \bibinfo {author} {\bibfnamefont {H.}~\bibnamefont {Nakayama}},\ and\ \bibinfo {author} {\bibfnamefont {T.}~\bibnamefont {Nishioka}},\ }\href@noop {} {\bibinfo {title} {{Conformal defects of general dimensions at finite temperature}}} (\bibinfo {year} {2026}),\ \Eprint {https://arxiv.org/abs/2609.12720} {arXiv:2609.12720 [hep-th]} \BibitemShut {NoStop}%
\bibitem [{\citenamefont {Artico}\ and\ \citenamefont {Chalabi}(2026)}]{Artico:2026rye}%
  \BibitemOpen
  \bibfield  {author} {\bibinfo {author} {\bibfnamefont {D.}~\bibnamefont {Artico}}\ and\ \bibinfo {author} {\bibfnamefont {A.}~\bibnamefont {Chalabi}},\ }\href@noop {} {\bibinfo {title} {{Boundaries and defects in conformal field theories at finite temperature}}} (\bibinfo {year} {2026}),\ \Eprint {https://arxiv.org/abs/2609.38130} {arXiv:2609.38130 [hep-th]} \BibitemShut {NoStop}%
\bibitem [{\citenamefont {Barrat}\ and\ \citenamefont {Giombi}(2026)}]{Barrat:2026ozj}%
  \BibitemOpen
  \bibfield  {author} {\bibinfo {author} {\bibfnamefont {J.}~\bibnamefont {Barrat}}\ and\ \bibinfo {author} {\bibfnamefont {S.}~\bibnamefont {Giombi}},\ }\href@noop {} {\bibinfo {title} {{The pinning-field line defect at finite temperature}}} (\bibinfo {year} {2026}),\ \Eprint {https://arxiv.org/abs/2611.00210} {arXiv:2611.00210 [hep-th]} \BibitemShut {NoStop}%
\bibitem [{\citenamefont {Dodelson}\ \emph {et~al.}(2024)\citenamefont {Dodelson}, \citenamefont {Iossa}, \citenamefont {Karlsson},\ and\ \citenamefont {Zhiboedov}}]{Dodelson:2023vrw}%
  \BibitemOpen
  \bibfield  {author} {\bibinfo {author} {\bibfnamefont {M.}~\bibnamefont {Dodelson}}, \bibinfo {author} {\bibfnamefont {C.}~\bibnamefont {Iossa}}, \bibinfo {author} {\bibfnamefont {R.}~\bibnamefont {Karlsson}},\ and\ \bibinfo {author} {\bibfnamefont {A.}~\bibnamefont {Zhiboedov}},\ }\bibfield  {title} {\bibinfo {title} {{A thermal product formula}},\ }\href {https://doi.org/10.1007/JHEP01(2024)036} {\bibfield  {journal} {\bibinfo  {journal} {JHEP}\ }\textbf {\bibinfo {volume} {01}}\bibfield  {number} {\bibinfo  {number} { (2024)},\ \bibinfo {pages} {036}},\ }\Eprint {https://arxiv.org/abs/2304.12339} {arXiv:2304.12339 [hep-th]} \BibitemShut {NoStop}%
\bibitem [{\citenamefont {Grozdanov}\ and\ \citenamefont {Vrbica}(2024)}]{Grozdanov:2024wgo}%
  \BibitemOpen
  \bibfield  {author} {\bibinfo {author} {\bibfnamefont {S.}~\bibnamefont {Grozdanov}}\ and\ \bibinfo {author} {\bibfnamefont {M.}~\bibnamefont {Vrbica}},\ }\bibfield  {title} {\bibinfo {title} {{Duality Constraints on Thermal Spectra of 3D Conformal Field Theories and 4D Quasinormal Modes}},\ }\href {https://doi.org/10.1103/PhysRevLett.133.211601} {\bibfield  {journal} {\bibinfo  {journal} {Phys. Rev. Lett.}\ }\textbf {\bibinfo {volume} {133}},\ \bibinfo {pages} {211601} (\bibinfo {year} {2024})},\ \Eprint {https://arxiv.org/abs/2406.19790} {arXiv:2406.19790 [hep-th]} \BibitemShut {NoStop}%
\bibitem [{\citenamefont {Benjamin}\ \emph {et~al.}(2024)\citenamefont {Benjamin}, \citenamefont {Lee}, \citenamefont {Ooguri},\ and\ \citenamefont {Simmons-Duffin}}]{Benjamin:2023qsc}%
  \BibitemOpen
  \bibfield  {author} {\bibinfo {author} {\bibfnamefont {N.}~\bibnamefont {Benjamin}}, \bibinfo {author} {\bibfnamefont {J.}~\bibnamefont {Lee}}, \bibinfo {author} {\bibfnamefont {H.}~\bibnamefont {Ooguri}},\ and\ \bibinfo {author} {\bibfnamefont {D.}~\bibnamefont {Simmons-Duffin}},\ }\bibfield  {title} {\bibinfo {title} {{Universal asymptotics for high energy CFT data}},\ }\href {https://doi.org/10.1007/JHEP03(2024)115} {\bibfield  {journal} {\bibinfo  {journal} {JHEP}\ }\textbf {\bibinfo {volume} {03}}\bibfield  {number} {\bibinfo  {number} { (2024)},\ \bibinfo {pages} {115}},\ }\Eprint {https://arxiv.org/abs/2306.08031} {arXiv:2306.08031 [hep-th]} \BibitemShut {NoStop}%
\bibitem [{\citenamefont {David}\ and\ \citenamefont {Kumar}(2025)}]{David:2024pir}%
  \BibitemOpen
  \bibfield  {author} {\bibinfo {author} {\bibfnamefont {J.~R.}\ \bibnamefont {David}}\ and\ \bibinfo {author} {\bibfnamefont {S.}~\bibnamefont {Kumar}},\ }\bibfield  {title} {\bibinfo {title} {{The large N vector model on S$^{1}$ {\texttimes} S$^{2}$}},\ }\href {https://doi.org/10.1007/JHEP03(2025)169} {\bibfield  {journal} {\bibinfo  {journal} {JHEP}\ }\textbf {\bibinfo {volume} {03}}\bibfield  {number} {\bibinfo  {number} { (2025)},\ \bibinfo {pages} {169}},\ }\Eprint {https://arxiv.org/abs/2411.18509} {arXiv:2411.18509 [hep-th]} \BibitemShut {NoStop}%
\bibitem [{\citenamefont {Caron-Huot}(2009)}]{Caron-Huot:2009ypo}%
  \BibitemOpen
  \bibfield  {author} {\bibinfo {author} {\bibfnamefont {S.}~\bibnamefont {Caron-Huot}},\ }\bibfield  {title} {\bibinfo {title} {{Asymptotics of thermal spectral functions}},\ }\href {https://doi.org/10.1103/PhysRevD.79.125009} {\bibfield  {journal} {\bibinfo  {journal} {Phys. Rev. D}\ }\textbf {\bibinfo {volume} {79}},\ \bibinfo {pages} {125009} (\bibinfo {year} {2009})},\ \Eprint {https://arxiv.org/abs/0903.3958} {arXiv:0903.3958 [hep-ph]} \BibitemShut {NoStop}%
\bibitem [{\citenamefont {Jia}\ and\ \citenamefont {Rangamani}(2026)}]{Jia:2026ryl}%
  \BibitemOpen
  \bibfield  {author} {\bibinfo {author} {\bibfnamefont {H.~F.}\ \bibnamefont {Jia}}\ and\ \bibinfo {author} {\bibfnamefont {M.}~\bibnamefont {Rangamani}},\ }\href@noop {} {\bibinfo {title} {{Exact holographic thermal spectral functions: OPE, non-perturbative corrections, and black hole singularity}}} (\bibinfo {year} {2026}),\ \Eprint {https://arxiv.org/abs/2604.10803} {arXiv:2604.10803 [hep-th]} \BibitemShut {NoStop}%
\bibitem [{\citenamefont {Grassi}\ and\ \citenamefont {Jia}(2026)}]{Grassi:2026ekz}%
  \BibitemOpen
  \bibfield  {author} {\bibinfo {author} {\bibfnamefont {A.}~\bibnamefont {Grassi}}\ and\ \bibinfo {author} {\bibfnamefont {H.~F.}\ \bibnamefont {Jia}},\ }\href@noop {} {\bibinfo {title} {{Resurgence of Black Holes in Thermal OPE}}} (\bibinfo {year} {2026}),\ \Eprint {https://arxiv.org/abs/2610.37554} {arXiv:2610.37554 [hep-th]} \BibitemShut {NoStop}%
\bibitem [{\citenamefont {Afkhami-Jeddi}\ \emph {et~al.}(2026)\citenamefont {Afkhami-Jeddi}, \citenamefont {Caron-Huot}, \citenamefont {Chakravarty},\ and\ \citenamefont {Maloney}}]{Afkhami-Jeddi:2025wra}%
  \BibitemOpen
  \bibfield  {author} {\bibinfo {author} {\bibfnamefont {N.}~\bibnamefont {Afkhami-Jeddi}}, \bibinfo {author} {\bibfnamefont {S.}~\bibnamefont {Caron-Huot}}, \bibinfo {author} {\bibfnamefont {J.}~\bibnamefont {Chakravarty}},\ and\ \bibinfo {author} {\bibfnamefont {A.}~\bibnamefont {Maloney}},\ }\bibfield  {title} {\bibinfo {title} {{Imprint of the black hole singularity on thermal two-point functions}},\ }\href {https://doi.org/10.1103/1j3s-fzjl} {\bibfield  {journal} {\bibinfo  {journal} {Phys. Rev. D}\ }\textbf {\bibinfo {volume} {114}},\ \bibinfo {pages} {025005} (\bibinfo {year} {2026})},\ \Eprint {https://arxiv.org/abs/2510.21673} {arXiv:2510.21673 [hep-th]} \BibitemShut {NoStop}%
\bibitem [{\citenamefont {Cardy}\ and\ \citenamefont {Mussardo}(1993)}]{Cardy:1993sx}%
  \BibitemOpen
  \bibfield  {author} {\bibinfo {author} {\bibfnamefont {J.~L.}\ \bibnamefont {Cardy}}\ and\ \bibinfo {author} {\bibfnamefont {G.}~\bibnamefont {Mussardo}},\ }\bibfield  {title} {\bibinfo {title} {{Universal properties of selfavoiding walks from two-dimensional field theory}},\ }\href {https://doi.org/10.1016/0550-3213(93)90525-T} {\bibfield  {journal} {\bibinfo  {journal} {Nucl. Phys. B}\ }\textbf {\bibinfo {volume} {410}},\ \bibinfo {pages} {451} (\bibinfo {year} {1993})},\ \Eprint {https://arxiv.org/abs/hep-th/9306028} {arXiv:hep-th/9306028} \BibitemShut {NoStop}%
\bibitem [{\citenamefont {Kaufman}(1949)}]{Kaufman:1949ks}%
  \BibitemOpen
  \bibfield  {author} {\bibinfo {author} {\bibfnamefont {B.}~\bibnamefont {Kaufman}},\ }\bibfield  {title} {\bibinfo {title} {{Crystal Statistics. 2. Partition Function Evaluated by Spinor Analysis}},\ }\href {https://doi.org/10.1103/PhysRev.76.1232} {\bibfield  {journal} {\bibinfo  {journal} {Phys. Rev.}\ }\textbf {\bibinfo {volume} {76}},\ \bibinfo {pages} {1232} (\bibinfo {year} {1949})}\BibitemShut {NoStop}%
\end{thebibliography}%
